\documentclass[acmsmall,nonacm]{acmart}

\usepackage{xcolor}
\usepackage{tikz}
\usepackage{complexity}
\usepackage{xspace}

\newcommand{\Ascr}{\mathcal{A}}

\newcommand{\Cscr}{\mathcal{C}}
\newcommand{\Dscr}{\mathcal{D}}
\newcommand{\Escr}{\mathcal{E}}
\newcommand{\Hscr}{\mathcal{H}}
\newcommand{\Iscr}{\mathcal{I}}
\newcommand{\Lscr}{\mathcal{L}}
\newcommand{\Mscr}{\mathcal{M}}
\newcommand{\Pscr}{\mathcal{P}}
\newcommand{\Xscr}{\mathcal{X}}

\newcommand{\Rplus}{\mathbb{R}^{\geq 0}}
\newcommand{\entropic}[1]{\Gamma^\ast_{#1}}
\newcommand{\supp}{\operatorname{supp}}

\newcommand{\upto}[1]{[#1]}
\newcommand{\pair}[2]{\langle #1, #2 \rangle}
\newcommand{\parent}{\operatorname{parent}}
\newcommand{\op}{\textrm{op}}
\renewcommand{\TC}{\operatorname{TC}}

\newcommand{\Shat}{\widehat{S}}
\newcommand{\bfB}{\mathbf{B}}

\newcommand{\SELECT}{\texttt{SELECT}\xspace}
\newcommand{\Var}{\mathsf{Var}}
\newcommand{\Const}{\mathsf{Const}}
\newcommand{\ar}{\operatorname{ar}}
\newcommand{\var}{\operatorname{var}}

\newcommand{\dom}{\operatorname{dom}}
\newcommand{\body}{\operatorname{body}}

\newcommand{\Hom}{\operatorname{Hom}}
\newcommand{\TD}{\operatorname{TD}}
\renewcommand{\cc}{\operatorname{cc}}
\newcommand{\CC}{\operatorname{CC}}
\newcommand{\contained}{\sqsubseteq}
\newcommand{\tup}[1]{\overline{#1}}
\newcommand{\card}[1]{\lvert #1 \rvert}

\newcommand{\id}{\operatorname{id}}

\newcommand{\ECV}{\text{\textsc{ECV}}\xspace}
\newcommand{\IIP}{\text{\textsc{IIP}}\xspace}
\newcommand{\MaxIIP}{\text{\textsc{Max-IIP}}\xspace}
\newcommand{\UnaryMaxIIP}{\text{\textsc{Unary-Max-IIP}}\xspace}
\newcommand{\UnaryIIP}{\text{\textsc{Unary-IIP}}\xspace}

\makeatletter
\DeclareRobustCommand{\BagCQC}{%
    \ensuremath{\mathsf{BagCQC}}%
    \@ifnextchar\bgroup{\bagcqc@left}{\xspace}}
\newcommand{\bagcqc@left}[1]{\IfBlankTF{#1}{\xspace}{\bagcqc@classes{#1}}}
\newcommand{\bagcqc@classes}[2]{\ensuremath{(#1,#2)}\xspace}
\makeatother
\newcommand{\SJF}{\mathsf{SJF}}
\newcommand{\HAr}{\BagCQC{\Hscr}{\ast}}
\newcommand{\ArH}{\BagCQC{\ast}{\Hscr}}
\newcommand{\ArAc}{\BagCQC{\ast}{\Ascr}}
\newcommand{\ArSJFH}{\BagCQC{\ast}{\Hscr_{\SJF}}}

\newcommand{\at}{\operatorname{at}}
\renewcommand{\path}{\operatorname{path}}
\newcommand{\desc}{\operatorname{desc}}
\newcommand{\low}{\ell}
\newcommand{\bvec}{\mathbf{b}}
\newcommand{\pvec}{\mathbf{p}}
\newcommand{\rvec}{\mathbf{r}}
\newcommand{\ivec}{{\boldsymbol{\iota}}}

\title{Bag Containment with Hierarchical Queries}

\author{Jesse Comer}
\email{jacomer@engineering.upenn.edu}
\orcid{0009-0006-9734-3457}
\affiliation{
    \institution{University of Pennsylvania}
    \city{Philadelphia}
    \state{Pennsylvania}
    \country{USA}
}
\renewcommand{\shortauthors}{Jesse Comer}



\begin{document}

\begin{abstract}
The decidability of conjunctive query containment under bag semantics is a longstanding open problem in database theory. We study the special cases of the problem in which one of the queries is required to be hierarchical. We prove that bag containment is $\NP$-complete when the contained query is hierarchical, with no restriction on the containing conjunctive query. Abo Khamis, Kolaitis, Ngo, and Suciu (2021) showed that the bag containment problem when the containing query is acyclic is computably equivalent to the \emph{max-information inequality problem} ($\MaxIIP$). We strengthen this result by showing the surprising \emph{polynomial-time} equivalence of the following four problems: bag containment with the containing query hierarchical, bag containment with the containing query acyclic, the $\MaxIIP$ problem, and the \emph{information inequality problem} ($\IIP$). The equivalence of $\MaxIIP$ and $\IIP$ answers an open problem of Abo Khamis et al.
\end{abstract}

\maketitle

\section{Introduction}
\label{sec:introduction}

The query containment problem is a fundamental problem in the management of data. It asks, given two queries $Q_1$ and $Q_2$, if for all databases $\Dscr$, every answer to $Q_1$ in $\Dscr$ is also an answer to $Q_2$. This problem has applications in query optimization~\cite{chandra1977optimal}, data integration~\cite{ullman2000information}, and query answering using views~\cite{halevy2001answering}. The decidability and complexity of the query containment problem are well understood under \emph{set semantics}, where duplicate answers are not allowed. In that context, the problem ranges from $\NP$-complete for conjunctive queries (CQs) ~\cite{chandra1977optimal} to undecidable for the entire relational algebra~\cite{abiteboul1995foundations}. For CQs in particular, the problem of containment reduces to the existence of a homomorphism between so-called \emph{canonical databases} representing the queries.

Over three decades ago, Chaudhuri and Vardi pointed out that set semantics do not faithfully capture the semantics of SQL~\cite{chaudhuri1993optimization}, whose \SELECT operator retains duplicate tuples by default. They argued that \emph{bag semantics}, under which duplicate answers are retained, represent the evaluation of these \emph{real} conjunctive queries. Under bag semantics, a conjunctive query is contained in another if the containing query returns every answer tuple \emph{with at least the same multiplicity} as the contained query does. The existence of a homomorphism between canonical databases is insufficient to guarantee containment in this sense. Since satisfying assignments for a CQ $Q$ in a database $\Dscr$ correspond to homomorphisms from the canonical database of $Q$ to $\Dscr$, the CQ containment problem becomes a question of \emph{homomorphism count domination} over all databases~\cite{abokhamis2020decision}.

For the full relational algebra, query containment under bag semantics is undecidable, following from the undecidability of satisfiability for relational algebra under set semantics. However, under bag semantics, it remains undecidable even for \emph{unions of conjunctive queries} (UCQs), by a reduction from Hilbert's 10th problem~\cite{ionnidis1995containment}. This is in contrast to the $\NP$-completeness of containment of UCQs under set semantics \cite{sagiv1980equivalences}. For CQs, the decidability of containment under bag semantics is a longstanding open problem. The problem is obviously co-semidecidable (that is, in the class $\coRE$), but no decision procedure for solving it is known. Despite decades of research attempting to establish or refute decidability of the problem, the strongest lower bound that has been achieved for the problem is $\NP$-hardness, leaving a striking gap between its known lower and upper bounds.

In this paper, we study the special cases of bag CQ containment in which either the contained or containing query must be \emph{hierarchical}: for each pair of existentially-quantified variables, the sets of atoms in which they occur are either disjoint, or one is a subset of the other. Hierarchical queries were originally identified in the study of probabilistic query evaluation~\cite{dalvi2012dichotomy}. Among \emph{self-join-free} Boolean CQ ($\SJF$), the hierarchical queries form the tractable side of dichotomies for probabilistic query inference~\cite{dalvi2012dichotomy}, Shapley value computation~\cite{livshits2021shapley}, and bag-set maximization~\cite{abokhamis2025unifying}.

Unless otherwise stated, we assume all CQs to be constant-free and Boolean\footnote{For $\BagCQC$, the version permitting output variables is computationally equivalent to the output variable-free setting~\cite{abokhamis2021bag}.}. For classes $\Cscr_L$ and $\Cscr_R$ of constant-free Boolean CQs, we write $\BagCQC{\Cscr_L}{\Cscr_R}$ to denote the following decision problem: given $Q_1 \in \Cscr_L$ and $Q_2 \in \Cscr_R$, is $Q_1$ contained in $Q_2$? We write $\ast$ on either side when an arbitrary constant-free Boolean CQ is permitted. We write $\Hscr$ and $\Ascr$ to denote the \emph{hierarchical} and \emph{$\alpha$-acyclic} sub-classes of constant-free Boolean queries, respectively, and $\BagCQC$ as shorthand for $\BagCQC{\ast}{\ast}$. We use \emph{bag-set semantics}, where databases are assumed not to contain duplicate tuples, while query answers may. For unrestricted Boolean CQs, bag-set containment and bag-bag containment (where databases may contain duplicates) are polynomial-time interreducible~\cite{jayram2006containment}.

The currently-known decidability frontier of the problem is fragmented, requiring substantial restrictions on the inputs. In particular, when the containing query is unrestricted, bag CQ containment is not known to be decidable when the contained query is restricted to any of the common forms of acyclic queries, including Berge-, $\beta$-, $\gamma$-, and $\alpha$-acyclic\footnote{In fact, under bag-set semantics, $\BagCQC{\Ascr}{\ast}$ admits a reduction from $\BagCQC$; this can be seen by making an arbitrary contained query $\alpha$-acyclic using a single fresh atom, with a fresh relation symbol, containing all of its variables.} conjunctive queries~\cite{fagin1983degrees}. For Boolean CQs, the hierarchy requirement is incomparable to Berge-acyclicity, and is more restrictive than the last three notions of acyclicity. This makes $\HAr$ a powerful candidate for expanding the decidability frontier; indeed, we show that it is decidable, and in fact $\NP$-complete.

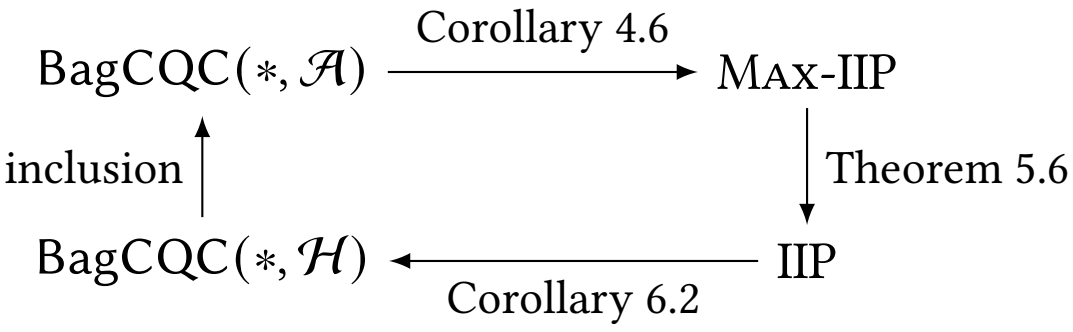
\begin{figure}
    \centering
    \begin{tikzpicture}[>=latex]
        \node (arac) at (0, 0) {$\ArAc$};
        \node (maxiip) at (4, 0) {$\MaxIIP$};
        \node (iip) at (4, -1.25) {$\IIP$};
        \node (arh) at (0, -1.25) {$\ArH$};

        \draw[->] (arac) -- node[above, font=\small] {Corollary~\ref{cor:poly-arac-maxiip}} (maxiip);
        \draw[->] (maxiip) -- node[right, font=\small] {Theorem~\ref{thm:poly-max-iip}} (iip);
        \draw[->] (iip) -- node[below, font=\small] {Corollary~\ref{cor:poly-iip-hierarchical}} (arh);
        \draw[->] (arh) -- node[left, font=\small] {inclusion} (arac);
    \end{tikzpicture}
    \caption{Polynomial-time reductions between bag CQ containment and information inequality problems.}
    \label{fig:intro-reductions}
    \Description{A clockwise cycle goes from acyclic-right containment to the max-information inequalities problem, to the information inequalities problem, and then to hierarchical-right containment. The final arrow returns to acyclic-right containment by inclusion, since every hierarchical Boolean CQ is acyclic.}
\end{figure}

Recent work by Abo Khamis et al.~\cite{abokhamis2021bag} derives deep connections between $\ArAc$ and information theory, particularly with \emph{information inequalities}\footnote{For a general survey of applications of information inequalities in database theory, see~\cite{suciu2023applications}.}. In particular, they showed that the problem is computably equivalent to the \emph{max-information inequalities problem} ($\MaxIIP$), which asks for the validity of a maximum over a finite collection of information inequalities. However, the decidability of both problems remains unknown; furthermore, the relationship of $\MaxIIP$ with the ostensibly simpler \emph{information inequalities problem} ($\IIP$) was also left as an open question in~\cite{abokhamis2021bag}. We use $\ArH$ as a vehicle for understanding these relationships in greater detail. More precisely, we provide a chain of polynomial time reductions as depicted in Figure~\ref{fig:intro-reductions}, establishing that, in fact, $\ArAc$, $\ArH$, $\MaxIIP$, and $\IIP$ are polynomial-time equivalent.

The equivalence between these four problems sharpens the connection between the bag containment problem and information inequalities identified by Abo Khamis et al. in~\cite{abokhamis2021bag}. On the database side, the equivalence between $\ArAc$ and $\ArH$ entails a substantial syntactic simplification of the containing query. On the information-theoretic side, we show that a max-information inequality can be reduced to a single information inequality, even with unary coefficients. If of them is decidable, then all four are decidable with only polynomial overhead.

\paragraph{Summary of Contributions.}
Our contributions in this paper are as follows.
\begin{itemize}
    \item In Section~\ref{sec:hierarchical-containment}, we show that $\HAr$ is $\NP$-complete.
    \item In Section~\ref{sec:containment-circuits}, we give a polynomial-time refinement of the exponential-time reduction from $\ArAc$ to $\MaxIIP$ given in~\cite{abokhamis2021bag}. We also show that $\MaxIIP$ can be reduced in polynomial time to its variant with information inequality coefficients encoded in unary.
    \item In Section~\ref{sec:maximum-elimination}, we answer an open question posed in~\cite{abokhamis2021bag}, showing that $\MaxIIP$ is polynomial-time reducible to $\IIP$ (and in particular, $\IIP$ with coefficients represented in unary).
    \item In Section~\ref{sec:hierarchical-right}, we produce a polynomial-time reduction from $\IIP$ to $\ArH$, completing the cycle in Figure~\ref{fig:intro-reductions}. In particular, $\ArAc$ reduces to $\BagCQC(\Ascr,\Hscr)$.
\end{itemize}

\paragraph*{Related Work.}
The bag containment problem for conjunctive queries was studied in~\cite{chaudhuri1993optimization}. The $\NP$-hardness of the general problem follows directly from the lower bound for CQ containment under set semantics~\cite{chandra1977optimal}. In~\cite{jayram2006containment}, the problem was shown to be undecidable when \emph{inequality atoms} are permitted. Several fragments of the form $\BagCQC{\Cscr_L}{\ast}$ are known. For example, $\BagCQC{\SJF}{\ast}$ admits an $O(n \log(n))$ solution~\cite{afrati2010query}. Self-join-free queries are an incomparable class to the hierarchical queries. When the contained query is \emph{join-uniform}, the problem is shown in~\cite{konstantinidis2026attacking} to be in the class $\class{2\text{-}coNEXP}$. All join-uniform queries are hierarchical, and so our $\NP$-completeness result for $\HAr$ provides a substantial improvement of the upper bound established in~\cite{konstantinidis2026attacking} for constant-free Boolean queries.

The \emph{homomorphism domination exponent}~\cite{kopparty2011homomorphism} of a pair of graphs $(H,G)$ is the largest real number $c$ such that, for all directed graphs $F$, the number of homomorphisms from $G$ to $F$ raised to $c$ is at most the number of homomorphisms from $H$ to $F$. For a signature with one binary relation symbol, the bag CQ containment problem asks whether the inequality holds at $c = 1$. In~\cite{kopparty2011homomorphism}, the authors use an entropy-based argument to show that linear programming can be used to decide the problem when $G$ is series-parallel and $H$ is chordal. Building on this argument,~\cite{abokhamis2021bag} shows that bag CQ containment is decidable in exponential time when the containing query is chordal and admits a simple junction tree. Our $\NP$ algorithm for $\HAr$ adapts the linear programming method of~\cite{kopparty2011homomorphism}, and we prove its correctness using an entropy-based sufficiency condition of~\cite{abokhamis2021bag}.

The primary connections between bag CQ containment and information theory were obtained in~\cite{abokhamis2021bag}. There, the authors introduce $\MaxIIP$ and show the computable equivalence between $\ArAc$ and $\MaxIIP$. Furthermore, the same authors showed in~\cite{abokhamis2020decision} that $\MaxIIP$ is Turing-reducible to $\IIP$ for the restricted class of \emph{group balanced} inputs to $\MaxIIP$. For our general polynomial-time reduction from $\MaxIIP$ to $\IIP$ uses a novel construction inspired by Shannon's notion of perfect secrecy~\cite{shannon1949communication}.

\section{Preliminaries}
\label{sec:preliminaries}

\paragraph*{Basic definitions.}
We fix disjoint, countably infinite sets $\Const$ and $\Var$ of \emph{constants} and variables, respectively. An element of $\Const \cup \Var$ is a \emph{term}. A \emph{schema} is a finite set of relation symbols $R$, each with an arity $\ar(R) \in \mathbb{Z}^+$. An \emph{atom} is an expression of the form $R(t_1, \hdots, t_k)$, where $R$ is a $k$-ary relation symbol and each $t_i$ is a term. A \emph{fact} is an atom whose terms are all constants. We write $\var(\alpha)$ to denote the set of variables occurring in an atom $\alpha$. For $n \in \mathbb{Z}^+$, we set $\upto{n}=\{1,\ldots,n\}$. A \emph{database} $\Dscr$ is a finite set of facts. For a set $A$ of atoms, $\dom(A)$ denotes the set of terms in $A$.

\subsubsection*{Conjunctive queries.}
A \emph{conjunctive query} (CQ) $Q$ is an expression of the form
\[
    Q(\tup{x}) \gets \alpha_1 \land \hdots \land \alpha_n,
\]
where $n \geq 1$, each $\alpha_i$ is an atom, and $\tup{x}$ is a tuple of distinct \emph{output variables}, each of which occurs in at least one of the atoms. We say that $Q$ is \emph{constant-free} if it contains no constants and \emph{Boolean} if $\tup{x}$ is empty. We write $\var(Q)$ to denote the set of variables occurring in $Q$ and set $\body(Q) = \{ \alpha_1, \hdots, \alpha_n \}$. The \emph{canonical database} of $Q$ is obtained from $\body(Q)$ by replacing its variables with distinct fresh constants. For the rest of this section, we assume all CQs are constant-free and Boolean.

\subsubsection*{Containment under bag semantics.}
For finite sets of atoms $A$ and $B$, a \emph{homomorphism} from $A$ to $B$ is a map $h: \dom(A) \to \dom(B)$ such that $R(t_1,\hdots,t_n) \in A$ implies $R(h(t_1),\hdots,h(t_n)) \in B$. We write $\Hom(A,B)$ for the set of homomorphisms from $A$ to $B$ and set $\hom(A,B)=\card{\Hom(A,B)}$. In this context, we will abuse notation slightly by equating a query $Q$ with $\body(Q)$, writing, for example, $\Hom(Q,\Dscr)$. The \emph{answer} to a Boolean CQ $Q$ in a database $\Dscr$ under \emph{bag-set semantics} is $Q(\Dscr) = \hom(Q,\Dscr)$. We say that $Q_1$ is contained in $Q_2$ (notation: $Q_1 \sqsubseteq Q_2$), if for every database $\Dscr$, we have that $Q_1(\Dscr) \leq Q_2(\Dscr)$. A database $\Dscr$ \emph{separates} $Q_1$ from $Q_2$, or is a \emph{separator} for the pair $(Q_1,Q_2)$, if $Q_1(\Dscr) > Q_2(\Dscr)$. The \emph{bag-set containment problem for conjunctive queries} $\BagCQC$ is to determine, given CQs $Q_1$ and $Q_2$, whether or not $Q_1 \sqsubseteq Q_2$. More generally, given sub-classes $\Cscr_L$ and $\Cscr_R$ of constant-free Boolean CQs, we write $\BagCQC{\Cscr_L}{\Cscr_R}$ for the problem of determining, given $Q_1 \in \Cscr_L$ and $Q_2 \in \Cscr_R$, whether or not $Q_1 \sqsubseteq Q_2$.

\subsubsection*{Graph notation and definitions.}
For a simple graph $G$, we write $V(G)$ and $E(G)$ to denote its vertex and edge sets, respectively. A simple graph is \emph{connected} if there is a simple path between any two vertices. A \emph{forest} is a graph containing no simple cycles, and a \emph{tree} is a connected forest. For $S \subseteq V(G)$, we write $G[S]$ to denote the \emph{subgraph of $G$ induced by $S$}, defined as the graph with vertex set $S$ and containing exactly the edges in $E(G)$ with both endpoints in $S$. We write $CC(G)$ to denote the set of connected components of a graph $G$, and we set $\cc(G) = \card{CC(G)}$. The \emph{Gaifman graph}~\cite{libkin2004elements} of a CQ $Q$ is the simple graph, denoted $G_Q$, with $V(G_Q) = \var(Q)$ and containing an edge $(x,y) \in E(G_Q)$ when $x$ and $y$ are distinct and both occur in some atom $\alpha \in \body(Q)$.

\subsubsection*{Tree Decompositions.}
Let $Q$ be a CQ. A \emph{tree decomposition} of $Q$ is a pair $D = (T,\chi)$, where $T$ is a forest and $\chi: V(T) \to \Pscr(\var(Q))$, where for each $\alpha \in \body(Q)$ there exists $v \in V(T)$ such that $\var(\alpha) \subseteq \chi(v)$, and for each $x \in \var(Q)$, $T[V']$ for $V' = \{ v \in V(T) \mid x \in \chi(v) \}$ is a connected tree. For each node $v \in V(T)$, we refer to $\chi(v)$ as the \emph{bag} at $v$. We write $\TD(Q)$ for the set of tree decompositions of $Q$. A \emph{join tree} for $Q$ is a tree decomposition $D = (T,\chi)$ where $T$ is connected and $V(T)$ consists of exactly one node $v_\alpha$ for each $\alpha \in \body(Q)$, where $\chi(v_\alpha) = \var(\alpha)$. A tree decomposition of $Q$ is a \emph{junction tree} if each of its bags is a maximal clique of $G_Q$.

\subsubsection*{Query classes.}
For a CQ $Q$ and variable $x \in \var(Q)$, we define $\at_Q(x) = \{ \alpha \in \body(Q) \mid x \in \var(\alpha) \}$. That is, $\at_Q(x)$ denotes the set of atoms in $Q$ in which $x$ occurs.

\begin{definition}[Hierarchical queries~\cite{dalvi2009probabilistic}]
    \label{def:hierarchical}
    A CQ $Q$ is \emph{hierarchical} if, for all variables $x$ and $y$, either $\at_Q(x) \subseteq \at_Q(y)$, $\at_Q(y) \subseteq \at_Q(x)$, or $\at_Q(x) \cap \at_Q(y) = \emptyset$.
\end{definition}

A CQ $Q$ is \emph{$\alpha$-acyclic} (or simply \emph{acyclic}) if a join tree for $Q$ exists. A CQ is \emph{self-join-free} if each relation symbol occurs at most once in $\body(Q)$. We write $\Ascr$, $\Hscr$, and $\Hscr_{\SJF}$ to denote the classes of $\alpha$-acyclic, hierarchical, and self-join-free hierarchical constant-free Boolean CQs, respectively.

\subsubsection*{Information theory.}
For background on the following definitions, see~\cite{cover2006elements}. All logarithms in this paper are base $2$. The \emph{entropy} of a random variable $X$ taking values in a finite set $\Xscr$ is defined by
\[
    H(X) = - \sum_{x \in \Xscr \,:\, p(x) > 0} p(x) \log(p(x)), \qquad\text{where}~ p(x) = \Pr[X = x].
\]
The \emph{support} of $X$ is $\supp(X) = \{x \in \Xscr \mid \Pr[X = x] > 0\}$. A family $(X_i)_{i \in I}$ of finite-valued random variables is \emph{jointly distributed} if each random variable in the family is defined over the same probability space. For $U \subseteq I$, we write $X_U = (X_i)_{i \in U}$ to denote the corresponding joint random variable. An \emph{entropic function} on a finite index set $I$ is a function $h: \Pscr(I) \to \Rplus$ such that, for some such family, we have $h(U) = H(X_U)$ for all $U \subseteq I$. The joint random variable indexed by the empty set is constant, so $h(\emptyset) = 0$. We write $\entropic{I}$ for the set of entropic functions on $I$.

The \emph{conditional entropy} of jointly distributed finite-valued random variables $X$ and $Y$ is given by $H(X \mid Y) = H(X,Y) - H(Y)$. For a finite index set $I$, $h \in \entropic{I}$, and $U,V \subseteq I$, we write $h(U \mid V) = h(U \cup V) - h(V)$; if $U = \{i\}$ is a singleton, we abbreviate $h(i \mid V) = h(\{i\} \mid V)$. Thus $h(U \mid V) = H(X_U \mid X_V)$. Conditional entropy is nonnegative and satisfies the following properties:
\begin{gather}
    h(U \mid V \cup W) \leq h(U \mid V),
        \tag{Conditioning}
        \label{eq:entropy-conditioning} \\
    h(I) = \sum_{j=1}^d h(i_j \mid \{i_1,\ldots,i_{j-1}\}).
        \tag{Chain rule}
        \label{eq:entropy-chain-rule}
\end{gather}
Here $U,V,W \subseteq I$, and $i_1,\ldots,i_d$ is any ordering of the index set $I$. The conditioning property states that additional conditioning cannot increase entropy.

The \emph{mutual information} of jointly distributed finite-valued random variables $X$ and $Y$ is given by
\[
    I(X; Y) = H(X) - H(X \mid Y) = H(X) + H(Y) - H(X,Y).
\]
$I(X; Y)$ is nonnegative and equal to zero if and only if $X$ and $Y$ are independent. The \emph{total correlation} of a finite-valued random tuple $X=(X_1,\ldots,X_n)$ is $\TC(X_1,\ldots,X_n) = \sum_{i=1}^n H(X_i) - H(X)$. It is nonnegative and equal to zero if and only if $X_1,\ldots,X_n$ are mutually independent.

\begin{definition}[Entropy expression of a tree decomposition, \cite{abokhamis2021bag}]
    \label{def:har-tree-decomposition}
    Let $D = (T,\chi)$ be a tree decomposition of a CQ $P$. For each connected component of $T$, choose a root node to orient the corresponding sub-tree of $T$. Define $\parent(v)$ for each non-root $v \in V(T)$ according to the chosen orientation. We define $E_D: \entropic{\var(P)} \to \mathbb{R}$ by
    \[
        E_D(h) = E_{T,\chi}(h) = \sum_{v \in V(T)} h( \, \chi(v) \mid S_v \, ),
        \qquad\text{where}\quad
        S_v =
        \begin{cases}
            \emptyset & \text{if $v$ is a root},\\
            \chi(v) \cap \chi(\parent(v)) & \text{otherwise}.
        \end{cases}
    \]
\end{definition}

For CQs $Q$ and $P$, a tree decomposition $D = (T,\chi)$ of $P$, and a homomorphism $\varphi \in \Hom(P,Q)$, we define $E_D \circ \varphi: \entropic{\var(Q)} \to \mathbb{R}$ by $(E_D \circ \varphi)(h) = \sum_{v \in V(T)} h \left( \varphi[\chi(v)] \mid \varphi[S_v] \right)$, where $\varphi[S]$ denotes the image of $S$ under $\varphi$ for $S \subseteq \var(P)$. Since $S_v \subseteq \chi(v)$, we have that $\varphi[S_v] \subseteq \varphi[\chi(v)]$, and so expanding the conditional entropies gives
\begin{equation}
    \label{eq:poly-tree-score}
    (E_D \circ \varphi)(h) = \sum_{v \in V(T)} \bigl(h(\varphi[\chi(v)]) - h(\varphi[S_v])\bigr).
\end{equation}

\begin{theorem}[{\cite[Theorem~4.2]{abokhamis2021bag}}]
    \label{thm:har-akns}
    Let $Q_1$, $Q_2$ be constant-free Boolean CQs with $\Hom(Q_2,Q_1)\neq\emptyset$. If every $h \in \entropic{\var(Q_1)}$ satisfies
    \[
        h(\var(Q_1))
            \leq
        \max_{D \in \TD(Q_2)} \max_{\varphi \in \Hom(Q_2,Q_1)} (E_D \circ \varphi)(h),
    \]
    then $Q_1 \contained Q_2$.
\end{theorem}

\subsubsection*{Information inequalities.}
An \emph{information inequality} is an expression of the form
\[
    0 \leq \sum_{S \subseteq I} c_S h(S),
\]
where $I$ is a finite index set and $c_S \in \mathbb{Z}$ for each $S \subseteq I$. The \emph{information inequality problem} ($\IIP$) asks, given a finite index set $I$ and a vector $c = (c_S)_{S \subseteq I}$, whether or not the expression is \emph{valid}; that is, whether or not it holds for all $h \in \entropic{I}$. For our complexity analysis, we assume $\IIP$ inputs are encoded with an enumeration of the index set $I$, as well as a list of pairs $(S,c_S)$ where $c_S \neq 0$, with $S$ listed by its elements and $c_S$ written in binary. Unlisted pairs are assumed to have zero coefficients.

For $k \in \mathbb{Z}^+$, a \emph{max-information inequality} is an expression of the form 
\[
    0 \leq \max_{1 \leq i \leq k} \sum_{S \subseteq I} c_{i,S} h(S),
\]
where $c_{i,S} \in \mathbb{Z}$ for each $S \subseteq I$ and $i \leq k$. The \emph{max-information inequality problem} ($\MaxIIP$) asks whether or not the expression is valid, holding for all $h \in \entropic{I}$. For our complexity analysis, we assume that $\MaxIIP$ inputs include $I$ and $k$ explicitly, with $k$ encoded in binary, as well as $k$ separate lists in the same format as $\IIP$, one for each coefficient vector $(c_{i,S})_{S \subseteq I}$.

The \emph{unary information inequality problem} ($\UnaryIIP$) and \emph{unary max-information inequality problem} ($\UnaryMaxIIP$) are the variants with the input coefficients encoded in unary. Clearly $\IIP \leq_p \MaxIIP$ and $\UnaryIIP \leq_p \IIP$, where $\leq_p$ denote polynomial-time many-one reducibility.

\section{\texorpdfstring{{\boldmath\HAr}}{BagCQC(H,*)}: Bag Containment of Hierarchical Queries}
\label{sec:hierarchical-containment}

This section proves our main decidability result, Theorem~\ref{thm:har-np}. First, given a hierarchical query $Q$, we define the class of \emph{branching databases} $B_Q(\bvec)$ for $Q$, each parameterized by an integer vector $\bvec = (b_x)_{x \in \var(Q)}$. Then, given an arbitrary CQ $P$, we provide an exact counting expression for $\hom(P,B_Q(\bvec))$. From the counting expression, we construct a linear program, adapted from~\cite{kopparty2011homomorphism}, whose feasible solutions yield branching databases separating $Q$ and $P$. Using the entropy criterion of~\cite{abokhamis2021bag}, we show that $Q$ is contained in $P$ whenever this linear program is infeasible. In general, this linear program is exponentially large in the input $(Q,P)$; however, by Helly's theorem~\cite{schrijver1999theory}, there exist polynomial-sized certificates of infeasibility, and hence $\HAr$ is in $\NP$. The $\NP$-hardness of $\HAr$ is based on a $3$-colorability reduction adapted from~\cite{konstantinidis2026attacking}.

For the remainder of this section, fix an arbitrary linear order $<$ on $\Var$. We now recall a well-known construction for constant-free, Boolean hierarchical queries $Q$.

\begin{proposition}[\cite{dalvi2012dichotomy}]
    \label{prop:har-forest}
    Let $Q$ be a constant-free Boolean hierarchical CQ. For $x, y \in \var(Q)$, define $x \prec_Q y$ if either $\at_Q(x) \subsetneq \at_Q(y)$ or $\at_Q(x) = \at_Q(y)$ and $x < y$.
    \begin{enumerate}
    \item There exists a unique rooted forest $F_Q$ with $\var(Q)$ as its vertex set such that $x$ is a strict ancestor of $y$ if and only if $y \prec_Q x$.
    \item For each $\alpha \in \body(Q)$, there is a unique variable $\low_Q(\alpha) \in \var(\alpha)$ with $\var(\alpha) = \path_Q(\low_Q(\alpha))$, where for $y \in \var(Q)$, we set $\path_Q(y) = \{ y \} \cup \{ x \in \var(Q) \mid y \prec_Q x \}$.
    \end{enumerate}
\end{proposition}

\subsection{Branching Databases}
\label{sec:har-branching}

Let $Q$ be an arbitrary constant-free Boolean hierarchical CQ; we will now adapt a construction of~\cite{kopparty2011homomorphism} by defining \emph{branching databases} for $Q$. Intuitively, a branching database $B_{Q}(\bvec)$ duplicates the structure of $F_{Q}$ by recursively introducing \emph{copies} of each variable according to its weights. Before defining this formally, we begin with an example.

\begin{example}
    \label{ex:har-branching}
    Consider the hierarchical query $Q^\ast \gets R(x, y, z) \land E(x, y) \land E(x, w)$ and the weight vector $\bvec = (b_x, b_y, b_z, b_w) = (2,1,2,2)$. Reading from the root $x$ downward, each path to a copy of $z$ gives an $R$-fact, and each path to a copy of $y$ or $w$ gives an $E$-fact. In this example, $a_{x'}^{i_1\cdots i_k}$ abbreviates the pair $\pair{x'}{(i_1,\ldots,i_k)}$, with indices listed from the root to $x'$.
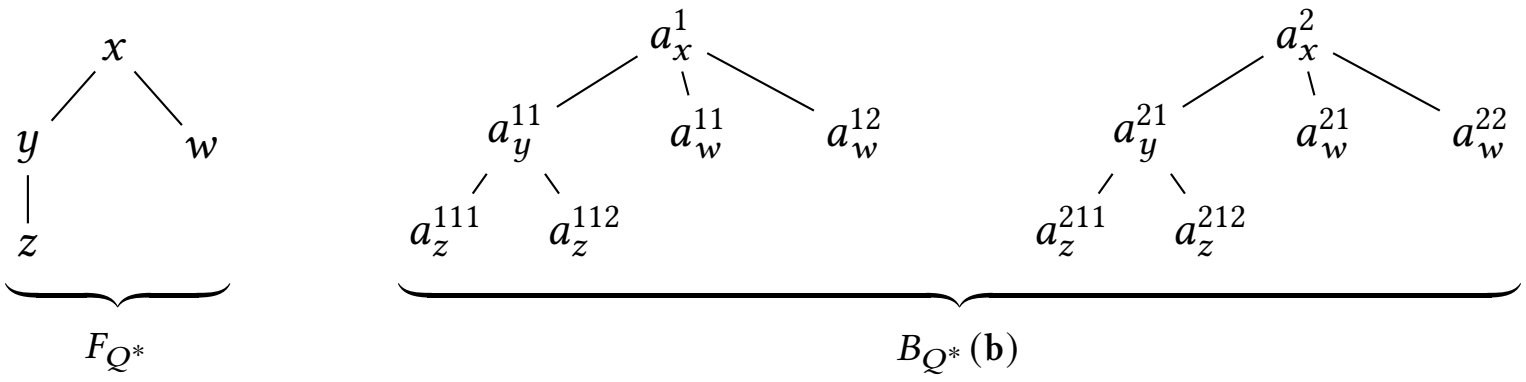
    \[
        \underbrace{\hbox{\begin{tikzpicture}[
    x=1.15cm,
    y=0.65cm,
    every node/.style={
        font=\small, inner sep=2pt
        }
    ]
    \node (x) at (0, 0) {$x$};
    \node (y) at (-0.5, -1) {$y$};
    \node (w) at (0.5, -1) {$w$};
    \node (z) at (-0.5, -2) {$z$};
    \draw (x) -- (y) -- (z);
    \draw (x) -- (w);
\end{tikzpicture}
\unskip}}_{F_{Q^\ast}}
        \hspace{3em}
        \underbrace{\hbox{\begin{tikzpicture}[
    x=1.15cm,
    y=0.65cm,
    every node/.style={font=\small,
    inner sep=2pt}
    ]
    \foreach \i/\shift in {1/0, 2/3.6} {
        \begin{scope}[xshift=\shift*1.15cm]
            \node (x\i) at (0, 0) {$a_x^{\i}$};
            \node (y\i) at (-0.9, -1) {$a_y^{\i1}$};
            \node (w\i1) at (0.15, -1) {$a_w^{\i1}$};
            \node (w\i2) at (1.05, -1) {$a_w^{\i2}$};
            \node (z\i1) at (-1.3, -2) {$a_z^{\i11}$};
            \node (z\i2) at (-0.5, -2) {$a_z^{\i12}$};
            \draw (x\i) -- (y\i);
            \draw (x\i) -- (w\i1);
            \draw (x\i) -- (w\i2);
            \draw (y\i) -- (z\i1);
            \draw (y\i) -- (z\i2);
        \end{scope}
    }
\end{tikzpicture}
\unskip}}_{B_{Q^\ast}(\bvec)}
    \]
    \Description{A hierarchical query's variable tree on the left with x at the top. The children of x are y and w, and the only child of y is z. On the right, a branching database with two copies of x, two copies of w, and two copies of z (for each corresponding parent).}

    $B_{Q^\ast}(\bvec)$ contains $2$ copies of $x$, $2 \cdot 1$ copies of $y$, $2 \cdot 2$ copies of $w$, and $2 \cdot 1 \cdot 2$ copies of $z$. That is, for each $x' \in \var(Q^\ast)$, the number of copies of $x'$ is $\prod_{y' \in \path_{Q^\ast}(x')} b_{y'}$.
\end{example}

\begin{definition}[Branching databases]
    \label{def:branching-db}
    Let $Q$ be a constant-free Boolean hierarchical CQ and fix a vector $\bvec = (b_x)_{x \in \var(Q)}$ of positive integers. An \emph{index vector} for $x \in \var(Q)$ over $\bvec$ is a vector $\ivec = (\iota_y)_{y \in \path_Q(x)}$ with $\iota_y \in \upto{b_y}$ for each $y \in \path_Q(x)$. For $y \in \path_Q(x)$, let $\ivec[y] = (\iota_z)_{z \in \path_Q(y)}$; that is, the prefix of $\ivec$ up to $y$. For each $x \in \var(Q)$ and index vector $\ivec$ for $x$ over $\bvec$, let $\pair{x}{\ivec}$ denote a distinct element of $\Const$, which we call a \emph{copy} of $x$. For each atom $\alpha = R(y_1, \hdots, y_n) \in \body(Q)$ with $x = \low_Q(\alpha)$, and each index vector $\ivec = (\iota_y)_{y \in \path_Q(x)}$ for $x$ over $\bvec$, let $\alpha^\ivec = R(\pair{y_1}{\ivec[y_1]},\hdots, \pair{y_n}{\ivec[y_n]})$. We define the \emph{branching database}
    \[
        B_Q(\bvec) = \left\{ \alpha^\ivec \mid \alpha \in \body(Q) ~\text{and}~ \ivec ~\text{is an index vector for}~ \low_Q(\alpha)~\text{over}~\bvec \right\}.
    \]
    The \emph{projection} from $B_Q(\bvec)$ to $Q$ is the map $\pi_Q^{\bvec}: \dom(B_Q(\bvec)) \to \var(Q)$ given by $\pi_Q^{\bvec}(\pair{x}{\ivec}) = x$.
\end{definition}

Clearly $\pi_Q^{\bvec} \in \Hom(B_Q(\bvec), Q)$. For a hierarchical query $Q$ and $x \in \var(Q)$, define $\desc_Q(x) = \{ y \in \var(Q) \mid y = x ~\text{or}~ y \prec_Q x \}$. Then, for a constant-free Boolean CQ $P$, $\varphi \in \Hom(P,Q)$ and $x \in \var(Q)$, we define
\begin{equation}
    \label{eq:har-coefficients}
    c_\varphi(x) = \cc \left( G_P[\varphi^{-1}(\desc_Q(x))] \right).
\end{equation}
The next lemma provides a closed form expression for counting homomorphisms from an arbitrary CQ into a branching database of a hierarchical query.

\begin{lemma}
    \label{lem:har-count}
    Let $P$, $Q$ be constant-free Boolean CQs with $Q$ hierarchical, and let $\bvec = (b_x)_{x \in \var(Q)}$ be a vector of positive integers. Then
    \begin{equation}
        \label{eq:har-exact-count}
        \hom(P,B_Q(\bvec)) = \sum_{\varphi \in \Hom(P,Q)} \prod_{x \in \var(Q)} b_x^{c_\varphi(x)}.
    \end{equation}
\end{lemma}

The full proof of Lemma~\ref{lem:har-count} adapts a counting argument for directed graphs given in~\cite{kopparty2011homomorphism} and can be found in Appendix~\ref{app:hierarchical-containment}. Intuitively, the proof partitions $\Hom(P,B_Q(\bvec))$ according to the maps in $\Hom(P,Q)$ induced by post-composing with $\pi^\bvec_Q$. For each $\varphi \in \Hom(P,Q)$, and $x \in \var(Q)$, the variables of $P$ mapping into $\desc_Q(x)$ require a choice of $x$-coordinate in $[b_x]$. Within each connected component of $G_P[\varphi^{-1}(\desc_Q(x))]$, these choices must agree; however, the choice can be made independently for each component.

\subsection{Bag Containment of Hierarchical Queries via Linear Programming}
\label{sec:har-lp}

We now adapt the linear program of~\cite{kopparty2011homomorphism} to identify separating branching databases. For the remainder of this section, fix constant-free Boolean CQs $P$ and $Q$ with $Q$ hierarchical, and define $c_\varphi(x)$ as in \eqref{eq:har-coefficients}. Let $\pvec = (p_x)_{x \in \var(Q)}$ be a vector of real-valued variables, and consider the following linear program:
\begin{equation}
    \label{eq:har-lp}
    p_x \geq 0 \quad (x \in \var(Q)),
    \qquad
    \sum_{x \in \var(Q)} (1-c_\varphi(x))p_x \geq 1
    \quad (\varphi \in \Hom(P,Q)).
\end{equation}

Note that, in general,~\eqref{eq:har-lp} is exponentially-large in the size of the corresponding $\HAr$ input $(Q,P)$ because it has one constraint per homomorphism in $\Hom(P,Q)$. Using standard linear programming algorithms, we can compute a rational solution to~\eqref{eq:har-lp}, in time polynomial in the length of the encoding of (4), whenever one exists. The following lemma, whose proof is in Appendix~\ref{app:hierarchical-containment}, states that such a solution entails the existence of a branching database separating $Q$ from $P$.

\begin{lemma}
    \label{lem:har-feasible}
    Let $\rvec = (r_x)_{x \in \var(Q)}$ be an integral solution for~\eqref{eq:har-lp}, and set $\bvec = (b_x)_{x \in \var(Q)}$ with $b_x = t^{r_x}$ for each $x \in \var(Q)$. For every integer $t \geq 2$ with $t > \hom(P,Q)$, the branching database $B_Q(\bvec)$ separates $Q$ from $P$.
\end{lemma}

The following converse lemma is proven using Theorem~\ref{thm:har-akns} (see Appendix~\ref{app:hierarchical-containment}).

\begin{lemma}
    \label{lem:har-infeasible}
    If~\eqref{eq:har-lp} is infeasible, then $Q\contained P$.
\end{lemma}

Combining lemmas~\ref{lem:har-feasible} and~\ref{lem:har-infeasible} yields the following theorem.

\begin{theorem}
    \label{thm:har-core}
    Let $P$, $Q$ be constant-free Boolean CQs, and suppose that $Q$ is hierarchical. Then $Q \contained P$ if and only if~\eqref{eq:har-lp} has no real solution.
\end{theorem}

We are now ready to prove the main result of this section.

\begin{theorem}
    \label{thm:har-np}
    $\HAr$ is NP-complete.
\end{theorem}

\begin{proof}[Proof of Theorem~\ref{thm:har-np}]
    Let $P$, $Q$ be constant-free Boolean CQs with $Q$ hierarchical, and consider the corresponding linear program~\eqref{eq:har-lp}. The program uses $\card{\var(Q)}$ variables, so by Theorem~\ref{thm:har-core} and Helly's theorem~\cite{schrijver1999theory}, we have that $Q \contained P$ if and only if there exist at most $\card{\var(Q)}+1$ homomorphism constraints of the program which, together with the $p_x \geq 0$ constraints, are infeasible. Thus for membership in $\NP$, it suffices to guess at most $\card{\var(Q)}+1$ homomorphisms, compute the corresponding coefficients via depth-first search, and accept the input whenever the resulting program is infeasible. This can all be done in polynomial time, and so $\HAr \in \NP$. The proof of $\NP$-hardness can be found in Appendix~\ref{app:hierarchical-containment}.
\end{proof}

\section{Containment and information inequalities}
\label{sec:containment-circuits}

Recall that $\IIP$ and $\MaxIIP$, defined in Section~\ref{sec:preliminaries}, use inputs with sparse, binary encodings.

\begin{theorem}
    \label{thm:poly-equivalence}
    The following problems are polynomial-time many-one equivalent via the reductions
    \begin{equation}
        \label{eq:poly-cycle}
        \ArAc \leq_p \MaxIIP
        \leq_p \IIP
        \leq_p \ArH
        \leq_p \ArAc.
    \end{equation}
\end{theorem}

It was shown in~\cite{abokhamis2021bag} that $\ArAc$ is many-one reducible (and, in fact, computably equivalent) to $\MaxIIP$. In this section, we refine this reduction, showing that $\ArAc \leq_p \UnaryMaxIIP$, from which the first reduction of~\eqref{eq:poly-cycle} follows immediately. For this, first note that the sufficient condition in Theorem~\ref{thm:har-akns} is also necessary for acyclic containing queries. We show that fixing a join tree for the containing query allows us to eliminate the max over all tree decompositions in the inequality of Theorem~\ref{thm:har-akns}. Then, we use this join tree to construct, in polynomial time, a circuit that computes the maximum over the homomorphisms (of which there may be exponentially many) and subtracts the joint entropy of the variables of the contained query. The output of this circuit is nonnegative precisely when the inequality for the fixed join tree holds for a given entropic function $h$. We then encode each gate of the circuit using a constant number of linear expressions with unary coefficients to produce a max-information inequality which is valid exactly when containment holds.

\subsection{From \texorpdfstring{{\boldmath\ArAc}}{BagCQC(*,\mathcal{A})} to entropy circuit validity}
\label{sec:poly-tree-circuit}

While Theorem~\ref{thm:har-akns} states its criterion with a maximum operator over tree decompositions for $Q_2$, the authors note in~\cite[Section~4.2]{abokhamis2021bag} that it suffices to consider the value of the subexpression for a fixed junction tree on the maximal cliques of the Gaifman graph. The following related but separate lemma, whose proof is in Appendix~\ref{app:containment-circuits}, states that any join tree suffices.

\begin{lemma}
    \label{lem:poly-fixed-tree}
    Let $Q$, $P$ be constant-free Boolean CQs with $P$ acyclic. Assume $\Hom(P,Q) \neq \emptyset$ and let $D$ be a join tree of $P$. Then $Q \contained P$ if and only if, for every $h \in \entropic{\var(Q)}$, we have
    \begin{equation}
        \label{eq:poly-criterion}
        h(\var(Q))
            \leq
        \max_{\varphi \in \Hom(P,Q)} (E_D \circ \varphi)(h).
    \end{equation}
\end{lemma}

In order to encode the condition~\eqref{eq:poly-criterion} efficiently, we use the following specialized max-plus circuits.

\begin{definition}
    An \emph{entropy circuit} $C$ on a finite index set $I$ is a directed acyclic graph with one sink node. Its source nodes are labeled with pairs $(s, S)$, where $s \in \{ +, - \}$ and $S \subseteq I$, and each non-source node is labeled by $\op \in \{ +, \max \}$, and must have at most two predecessors. Non-sink nodes are permitted arbitrarily-many successors.
\end{definition}

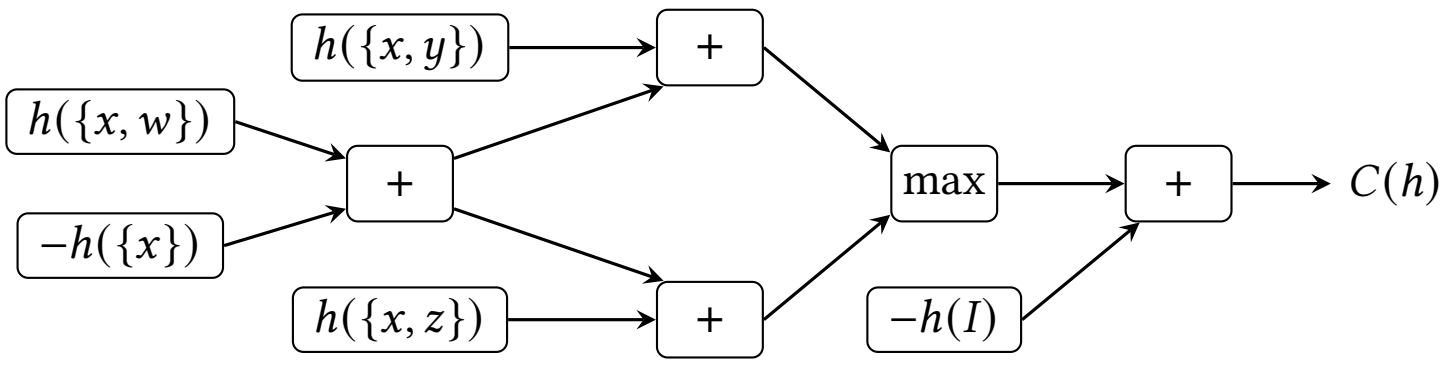
\begin{figure}[!b]
    \centering
    \begin{tikzpicture}[
        font=\small,
        leaf/.style={draw,rounded corners=2pt,inner xsep=4pt,inner ysep=2pt},
        gate/.style={draw,rounded corners=2pt,minimum width=7mm,minimum height=5mm,inner sep=2pt},
        wire/.style={->,>=stealth,draw,semithick}
    ]
        \node[leaf] (xw) at (0,0.41) {$h(\{x,w\})$};
        \node[leaf] (x) at (0,-0.41) {$-h(\{x\})$};
        \node[gate] (shared) at (1.85,0) {$+$};
        \node[leaf] (xy) at (1.85,0.90) {$h(\{x,y\})$};
        \node[leaf] (xz) at (1.85,-0.90) {$h(\{x,z\})$};
        \node[gate] (first) at (3.9,0.90) {$+$};
        \node[gate] (second) at (3.9,-0.90) {$+$};
        \node[gate] (maximum) at (5.45,0) {$\max$};
        \node[leaf] (all) at (5.45,-0.90) {$-h(I)$};
        \node[gate] (output) at (7.0,0) {$+$};
        \draw[wire] (xw.east) -- (shared.155);
        \draw[wire] (x.east) -- (shared.205);
        \draw[wire] (xy.east) -- (first.west);
        \draw[wire] (xz.east) -- (second.west);
        \draw[wire] (shared.25) -- (first.220);
        \draw[wire] (shared.335) -- (second.140);
        \draw[wire] (first.east) -- (maximum.150);
        \draw[wire] (second.east) -- (maximum.210);
        \draw[wire] (maximum.east) -- (output.west);
        \draw[wire] (all.east) -- (output.225);
        \draw[wire] (output.east) -- ++(.65,0) node[right] {$C(h)$};
    \end{tikzpicture}
    \caption{An entropy circuit which computes the values of $\max_{\varphi\in\Hom(P,Q)}(E_D\circ\varphi)(h)-h(I)$ for the queries $Q \gets R(x,y), R(x,z), T(x,w)$ and $P \gets R(x,y), T(x,z)$ with $I = \var(Q)$ over a join tree $D$ rooted at the $R$-atom of $P$. There are exactly two homomorphisms from $P$ to $Q$; the two inputs to the max gate correspond to the possible images of $R(x,y)$ (namely, $R(x,y)$ and $R(x,z)$). Both homomorphisms send $T(x,z)$ to $T(x,w)$, so the two branches share the gate computing $h(\{x,w\})-h(\{x\})$.}
    \label{fig:entropy-circuit}
    \Description{An entropy circuit. The leaves are the entropy at x and y, the entropy at x and w, the negation of the entropy of x, and the entropy at x and z. The sum of the value at the second and third leaves is summed with the value of the first. The sum of the second and third leaves is also summed with the value of the fourth. The maximum of these two quantities is added to the negative of the entropy on the entire set I, which is the output of the circuit.}
\end{figure}

For $h \in \entropic{I}$, the \emph{value} of a source node labeled $(+,S)$ is $h(S)$, while that of one labeled $(-,S)$ is $-h(S)$. The value of a non-source node is obtained by summing or taking the maximum of the values of its predecessors, using the same value for both arguments if the node has only one predecessor. We write $C(h)$ for the value of the sink. Figure~\ref{fig:entropy-circuit} depicts the circuit construction used in the proof of Lemma~\ref{lem:poly-tree}, whose full proof can be found in Appendix~\ref{app:containment-circuits}.

The \emph{entropy circuit validity problem} ($\ECV$) asks, given a finite index set $I$ and an entropy circuit $C$ on $I$, whether $C(h)\geq 0$ for every $h \in \entropic{I}$. We assume $C$ is encoded using sparse, labeled adjacency lists; in particular, each source node is labeled with an explicit list of the corresponding subset of $I$.

\begin{lemma}
    \label{lem:poly-tree}
    $\ArAc\leq_p\ECV$.
\end{lemma}

\subsection{From entropy circuit validity to \texorpdfstring{\textbf{\UnaryMaxIIP}}{Unary-Max-IIP}}
\label{sec:poly-gates}

\begin{lemma}
    \label{lem:poly-gates}
    $\ECV\leq_p\UnaryMaxIIP$.
\end{lemma}
\begin{proof}
    Fix an input $(I,C)$ to $\ECV$. For each gate $g$, we define a linear entropy expression $z_g$ as follows. If $g$ is a source, then $z_g$ is its value (either $h(S)$ or $-h(S)$). Otherwise, we set $z_g = H(U_g) - H(V_g)$, where $U_g$ and $V_g$ are fresh random variables. For each non-source node $g$, let $g_1$, $g_2$ denote its predecessors with $g_1 = g_2$ if $g$ only has one predecessor. Let $\mathcal E$ consist of the following expressions. For a gate with label $+$, include $z_{g_1} + z_{g_2} - z_g$, and for a gate with label $\max$, include $z_{g_1} - z_g$ and $z_{g_2} - z_g$. We also include $z_o$, where $o$ is the sink. Our input for $\UnaryMaxIIP$ is the inequality $0 \leq \max_{e\in\mathcal E}e$. Its index set consists of $I$ and the fresh indices for the $U_g$ and $V_g$.

    If a jointly distributed family violates the output inequality, then every expression in $\Escr$ is negative. Thus $z_{g_1} + z_{g_2}< z_g$ holds for each $+$ gate, both $z_{g_1} < z_g$ and $z_{g_2} < z_g$ hold for each $\max$ gate, and $z_o < 0$ holds for the sink. Let $h$ be the entropy function of such a family restricted to $I$. At the sources, $z_g$ equals the circuit value on $h$. Since addition and maximum are nondecreasing in each argument, it can be shown by induction on the position of $g$ in a topological ordering of $C$ that $z_g$ bounds the value of gate $g$ on $h$ from above. The sink inequality then gives $C(h) \leq z_o < 0$.

    Conversely, let $h$ be an entropic function with $C(h) < 0$. We first choose real numbers $z_g$ satisfying all the strict inequalities. Keep each source at its value on $h$. In topological order, set $z_g = z_{g_1} + z_{g_2} + \epsilon$ at each $+$ gate, and $z_g = \max\{z_{g_1},z_{g_2}\} + \epsilon$ at each $\max$ gate. Every $\epsilon > 0$ makes the gate inequalities strict. At $\epsilon = 0$, the sink has value $C(h)$, and its value depends continuously on $\epsilon$ because addition and maximum are continuous. Thus we can choose some $\epsilon > 0$ for which $z_o$ is still negative.

    Finally, we must show how to realize these numbers in an entropic function. For each non-source gate $g$, choose finite-valued random variables $U_g$, $V_g$ with entropies $\max\{ z_g, 0 \}$ and $\max\{ -z_g, 0 \}$, respectively. Such variables exist for any prescribed entropy $r \geq 0$. On an alphabet of size $m$ with $\log(m) \geq r$, entropy varies continuously from $0$ to $\log(m)$ along the segment from a point mass to the uniform distribution. Take all the new variables mutually independent and independent of a family realizing $h$. The resulting family extends $h$ and satisfies $H(U_g) - H(V_g) = z_g$ at every non-source gate. Hence every expression in $\Escr$ is negative, so the output inequality is invalid. Besides the sink term $z_o$, each gate contributes at most two expressions, each with a constant number of signed entropy terms, so the output inequality can be written in unary in polynomial time.
\end{proof}

\begin{corollary}
    \label{cor:poly-arac-maxiip}
    $\ArAc \leq_p \MaxIIP$.
\end{corollary}
\begin{proof}
    By Lemmas~\ref{lem:poly-tree} and~\ref{lem:poly-gates} and converting unary coefficients to binary.
\end{proof}

Lemma~\ref{lem:poly-gates} also enables us to convert a max-information inequality to one with unary coefficients.

\begin{corollary}
    \label{cor:poly-small-mass}
    $\MaxIIP \leq_p \UnaryMaxIIP$.
\end{corollary}
\begin{proof}
    By Lemma~\ref{lem:poly-gates}, it suffices to show that $\MaxIIP \leq_p \ECV$. For this, fix an instance $\Phi$ of $\MaxIIP$, and we construct an instance $\Phi'$ of $\ECV$ as follows. For each listed nonzero coefficient $c_{i,S}$ of $\Phi$, let $v_{i,S}$ be a (source) node of $\Phi'$ with label $(+,S)$ if $c_{i,S}$ is positive and $(-,S)$ otherwise.
    
    Fix a nonzero coefficient $c_{i,S}$ and let $\card{c_{i,S}} = \sum_{j=0}^{\ell-1} b_j 2^j$ be its representation in binary. Set $v_0 = v_{i,S}$. For each $1 \leq j< \ell$, add a $+$ gate $v_j$ whose sole predecessor is $v_{j-1}$. Each such gate doubles its predecessor's value, so $v_j$ computes $2^j$ times the value of $v_{i,S}$. Using binary $+$ gates, sum the values of those $v_j$ for which $b_j = 1$. Since $v_{i,S}$ already supplies the sign, this sum is $c_{i,S} h(S)$. The construction uses at most $\ell - 1$ doublings and $\ell - 1$ further additions. Sum the terms for each $i$, using $h(\emptyset)$ for an empty sum, and take the maximum over $i$. This circuit is valid exactly when $\Phi$ is valid.
\end{proof}

\section{From maximum to singular information inequalities}
\label{sec:maximum-elimination}

We reduce $\UnaryMaxIIP$ to $\UnaryIIP$ using a cryptographically motivated encoding (Definition~\ref{def:maximum-elimination-map}). A \emph{message random variable} $M$ is a finite-valued random variable, and we refer to $m \in \supp(M)$ as a \emph{message}. A \emph{key random variable} $K$ is a random variable whose values $k$, called \emph{keys}, are bit strings in $\{ 0,1 \}^L$ for some fixed $L \in \mathbb{N}$. A \emph{block} of a key $k$ is a contiguous substring of $k$. Let $K_i$ denote the random variable whose value is the $i^{th}$ bit of $K$, so that $K = (K_1, \hdots, K_L)$; then for $1 \leq t \leq t' \leq L$, we define the \emph{$\ell$-bit block random variable} $B_{t,t'} = (K_t, \hdots, K_{t'})$, where $\ell = t' - t + 1$; we also allow the empty tuple as a $0$-bit block random variable. An \emph{$\ell$-bit encoding of $M$} is an injective map $e: \supp(M) \to \{ 0,1 \}^\ell$.

Given a message random variable $M$, a \emph{ciphertext random variable} is a finite-valued random variable $C$ jointly distributed with $M$. Each $c \in \supp(C)$ is a \emph{ciphertext}, interpreted as an encrypted message. Following Shannon's notion of perfect secrecy~\cite{shannon1949communication}, we say that $C$ \emph{perfectly hides} $M$ if $C$ and $M$ are independent. Intuitively, this means that observing a ciphertext does not provide any information about the message. For jointly distributed finite-valued random variables $M$ and $Z$, we say that $M$ is \emph{recoverable} from $Z$ if there is a function $d : \supp(Z) \to \supp(M)$ such that $\Pr[d(Z) = M] = 1$. In other words, each observed value of $Z$ determines a unique value of $M$. Equivalently, $H(M \mid Z) = 0$.

Given an $\ell$-bit encoding $e$ of $M$ and an $\ell$-bit block random variable $B$ of $K$ jointly distributed with $M$, we define the ciphertext random variable $C_{e,B} = e(M) \oplus B$, where $\oplus$ denotes the bitwise XOR operation. Observe that $M$ is recoverable from $(B,C_{e,B})$ by taking $d(b,c) = e^{-1}(c \oplus b)$, since $C_{e,B} \oplus B = e(M)$. When $B$ is uniform on $\{ 0,1 \}^\ell$ and independent of $M$, $C_{e,B}$ perfectly hides $M$; in particular, the special case of $B = K$ is the classical \emph{one-time pad}. A \emph{message list} is a finite sequence $\Mscr = ((M_j, e_j))_{1 \leq j \leq n}$ with $n \in \mathbb{N}$, where each $M_j$ is a message random variable and each $e_j$ is an $\ell_j$-bit encoding of $M_j$. The \emph{encoded length} of $\Mscr$ is $\ell(\Mscr) = \sum_{j=1}^n \ell_j$.

In our reduction from $\UnaryMaxIIP$ to $\UnaryIIP$, each expression over which we take a maximum in the input instance will correspond to a message list. We use the same uniformly random key for all lists, assigning one block to each entry. Within each list these blocks are disjoint and hence mutually independent. To make this idea precise, we use the following notion.

\begin{definition}[Shared-key encryption schemes]
    \label{def:shared-key-encryption}
    Let $\Mscr_1, \hdots, \Mscr_k$ be message lists with $k \geq 1$ whose message random variables are all jointly distributed. A \emph{shared-key encryption scheme} for these lists is a pair $(K,\vec{\Lscr})$, where $\vec{\Lscr} = (\Lscr_1, \hdots, \Lscr_k)$, defined as follows. Let $L = \max_{1 \leq i \leq k} \ell(\Mscr_i)$, and let $K$ be a key random variable uniform on $\{ 0,1 \}^L$ and independent of the joint random variable formed by all of the message random variables. For each list $\Mscr_i = ((M_j, e_j))_{1 \leq j \leq n}$, let $\ell_j$ denote the length of the encoding $e_j$. Define $B_1,\hdots,B_n$ to be the block random variables of length $\ell_1, \hdots, \ell_n$ whose concatenation is the first $\ell(\Mscr_i)$ bits of $K$. Set $\Lscr_i = ((M_j, B_j, C_{e_j,B_j}))_{1 \leq j \leq n}$. 
\end{definition}

\begin{example}
    \label{ex:shared-key-lists}
    Suppose $\Mscr_1$ has two entries with encoding lengths $3$ and $2$, while $\Mscr_2$ has one entry with encoding length $4$. Then $L = \max\{3 + 2, 4\} = 5$. The diagram shows the encoding scheme for the key value $10110$. Each ciphertext bit is the XOR of the encoded bit and the corresponding key bit. When $K$ is uniform and independent of the tuple of all three message random variables, each ciphertext perfectly hides its message, despite the re-use of the first four bits of the key. Since $K$ is uniform, the two disjoint blocks used by $\Mscr_1$ are independent.
    \[
        \begin{tikzpicture}[
    x=1.25cm, y=0.43cm,
    every node/.style={inner sep=0.6pt, font=\small\sffamily},
    row label/.style={anchor=east},
    bit/.style={font=\small\ttfamily}
]
    \node[row label] at (-0.10,0) {Column $t$};
    \node[row label] at (-0.10,-1) {Key bit $K_t$};
    \draw[semithick] (0,-0.52) rectangle (5,-1.48);
    \foreach \t/\keybit in {1/1,2/0,3/1,4/1,5/0} {
        \node at (\t-0.5,0) {\t};
        \node[bit] at (\t-0.5,-1) {\keybit};
    }
    \foreach \t in {1,...,4} {
        \draw[thin] (\t,-0.52) -- (\t,-1.48);
    }
    \foreach \level/\listnumber/\lastcol in {-2.30/1/5,-5.65/2/4} {
        \node[row label] at (-0.10,\level) {$\Mscr_{\listnumber}$};
        \node[row label] at (-0.10,\level-1) {Encoded};
        \node[row label] at (-0.10,\level-2) {Ciphertext};
        \foreach \offset in {0.5,1.5} {
            \draw[thin] (-1.45,\level-\offset) -- (\lastcol,\level-\offset);
        }
    }
    \foreach \startcol/\endcol/\level/\messageindex in {0/3/-2.30/1,3/5/-2.30/2,0/4/-5.65/1} {
        \draw[semithick] (\startcol,\level+0.48) rectangle (\endcol,\level-2.48);
        \node at ({(\startcol+\endcol)/2},\level) {Message~\messageindex};
    }
    \foreach \t/\encoded/\cipher in {1/0/1,2/1/1,3/0/1,4/1/0,5/1/1} {
        \node[bit] at (\t-0.5,-3.30) {\encoded};
        \node[bit] at (\t-0.5,-4.30) {\cipher};
    }
    \foreach \t/\encoded/\cipher in {1/0/1,2/1/1,3/1/0,4/0/1} {
        \node[bit] at (\t-0.5,-6.65) {\encoded};
        \node[bit] at (\t-0.5,-7.65) {\cipher};
    }
\end{tikzpicture}

    \]
\end{example}

The proof of the following lemma is in Appendix~\ref{app:maximum-elimination}.

\begin{lemma}
    \label{lem:shared-key}
    Let $(K,\vec{\Lscr})$ be a shared-key encryption scheme. Then we have:
    \begin{description}
        \item[(Recoverability)] For each triple $(M,B,C)$ in any $\Lscr_i$, $M$ is recoverable from $(C,B)$;
        \item[(Perfect secrecy)] For each triple $(M,B,C)$ in any $\Lscr_i$, $C$ perfectly hides $M$; and
        \item[(Block independence)] The blocks within each $\Lscr_i$ are mutually independent.
    \end{description}
\end{lemma}

From Lemma~\ref{lem:shared-key} and the fact that $K$ determines each block (Definition~\ref{def:shared-key-encryption}), it follows that for each list $\Lscr_i = ((M_j,B_j,C_j))_{j=1}^{n}$ in a shared-key encryption scheme with key $K$, we have that $\sum_{j=1}^{n} H(M_j) \leq H(K)$. In other words, a \emph{single} entropy term $H(K)$ is an upper bound on the sum of the message entropies in each list, and hence on the \emph{maximum} of these sums over all lists.

The upper bound in the preceding paragraph fails in general for arbitrary lists of triples $(M_j, B_j, C_j)$ jointly distributed with $K$. For example, $K$ could be a constant random variable (and hence $H(K) = 0$) while $M_1$ has some positive entropy. Consequently, in order to obtain an upper bound that holds for arbitrary jointly distributed families of this kind, we introduce the notion of the \emph{penalty} $\Delta(K, \Lscr)$ for a list $\Lscr = ((M_j,B_j,C_j))_{j=1}^n$ relative to $K$, where the $M_j$, $B_j$, $C_j$ and $K$ are now arbitrary jointly distributed finite-valued random variables. The penalty will be defined so that, in general, $\sum_{j=1}^n H(M_j) \leq H(K) + \Delta(K, \Lscr)$, while $\Delta(K,\Lscr_i) = 0$ for every $1 \leq i \leq k$ if $(K,\vec{\Lscr})$ is a shared-key encryption scheme for $(\Mscr_1,\hdots,\Mscr_k)$.

The first relevant quantity in this penalty term is a measure of how much the ciphertext reveals about the message, how much uncertainty remains about the message given a block and ciphertext, and how much uncertainty remains about the block given the key. This is summarized in the term
\[
    T_K(M,B,C)=I(M;C)+H(M\mid B,C)+H(B\mid K).
\]
Furthermore, the blocks in a list may be dependent; this is measured by their \emph{total correlation} $\TC(B_1,\hdots,B_n)$. In particular, consider the case where $T_K(M_j,B_j,C_j) = 0$ for every entry of a list $\Lscr$. Then for each $j$, the summands of $T_K(M_j,B_j,C_j)$, since they are nonnegative, must equal zero. Hence $I(M_j;C_j) = 0$, and so $C_j$ perfectly hides $M_j$; $H(M_j \mid B_j,C_j) = 0$, and so $M_j$ is recoverable from $(B_j,C_j)$; and $H(B_j\mid K) = 0$, so $K$ determines $B_j$. Perfect secrecy entails that $H(M_j) = H(M_j \mid C_j)$. Recoverability entails that there exists a function $d$ such that $M_j = d(B_j,C_j)$ with probability one. For each $c \in \supp(C_j)$, conditional on $C_j=c$, $M_j$ is therefore a function of $B_j$ alone. Hence $H(M_j \mid C_j) \leq H(B_j \mid C_j)$, and so by conditioning, $H(M_j \mid C_j) \leq H(B_j)$. Since $K$ determines each $B_j$, it determines the joint random variable $(B_1,\hdots,B_n)$, and so $H(B_1,\hdots,B_n) \leq H(K)$. Summing over the list and using the definition of total correlation, we thus obtain
\[
    \sum_j H(M_j) \leq \sum_j H(B_j)
    = H(B_1,\hdots,B_n) + \TC(B_1,\hdots,B_n)
    \leq H(K) + \TC(B_1,\hdots,B_n).
\]
As a result, our penalty must take into account both the $T_K(M,B,C)$ terms as well as the total correlation, and so we define the \emph{penalty} of $\Lscr$ relative to $K$ to be
\begin{equation}
    \label{eq:poly-pad-penalty}
    \Delta(K, \Lscr) = \sum_{j=1}^n T_K(M_j,B_j,C_j) + \TC(B_1,\ldots,B_n).
\end{equation}

Fix a finite index set $I$ and a tuple $\Shat$ of $k \geq 1$ lists of subsets of $I$. Let $n_i$ denote the length of the $i^{th}$ list in $\Shat$ and let $S^i_j$ denote its $j^{th}$ entry. Let $\kappa$ and $b^i_j, c^i_j$ denote pairwise distinct fresh indices, and define $J(I,\Shat) = I \cup \{ \kappa \} \cup ( \bigcup_{i=1}^k \bigcup_{j=1}^{n_i} \{b^i_j,c^i_j\} )$. Given a jointly distributed family $(X_q)_{q \in I}$, each entry $S^i_j$ induces a message random variable $X_{S^i_j}$. We also add an index $\kappa$ for a shared key random variable, and indices $b^i_j$ and $c^i_j$ corresponding to the block and ciphertext for each entry. Note that our definition permits the same subset to occur multiple times in $\Shat$; each occurrence induces the same message random variable, but has its own corresponding block and ciphertext indices.

\begin{definition}[The map $F$]
    \label{def:maximum-elimination-map}
    Let $\Phi$ denote the $\UnaryMaxIIP$ instance $0 \leq \max_{i \leq k} L_i(h)$ on $I$, where $L_i(h) = \sum_{S \subseteq I} c_{i,S} h(S)$. Let $N(h) = \sum_{S \subseteq I} d_S h(S)$, where $d_S = \max\{ 0, -c_{1,S}, \hdots, -c_{k,S} \}$. Let $\Shat$ be the tuple of lists of length $k$ whose $i^{th}$ list contains $c_{i,S} + d_S$ copies of each nonempty subset $S$ occurring in $\Phi$ in the order in which they first appear in the encoding of $\Phi$. Adding $N(h)$ to both sides of $\Phi$ gives the equivalent inequality
    \begin{equation}
        \label{eq:poly-pad-normalization}
        N(h)\leq\max_{1\leq i\leq k}E_i(h),\qquad
        E_i(h)=L_i(h)+N(h)=\sum_{j=1}^{n_i} h(S^i_j).
    \end{equation}
    For a jointly distributed family $X = (X_a)_{a \in J(I,\Shat)}$ of finite-valued random variables, let $h^I_X$ denote the entropy function on $I$ given by $h^I_X(S) = H(X_S)$ for all $S \subseteq I$. Let $K = X_\kappa$, and define $\Lscr_i = ((M^i_j, B^i_j, C^i_j))_{j=1}^{n_i}$, where $(M^i_j, B^i_j, C^i_j) = (X_{S^i_j}, X_{b^i_j}, X_{c^i_j})$. Finally, we define $F(\Phi)$ as the information inequality on $J(I,\Shat)$ given by
    \begin{equation}
        \label{eq:poly-pad-output}
        0 \leq H(K) + \sum_{i=1}^k \Delta(K, \Lscr_i) - N(h^I_X).
    \end{equation}
\end{definition}

\begin{example}
    \label{ex:maximum-elimination-map}
    Consider the max-information inequality $0 \leq \max \{ 2 H(X) - H(X,Y), H(Y) - H(X,Y) \}$ over the index set $I = \{x,y\}$, where $X$ and $Y$ are the random variables at $x$ and $y$, respectively. Using the notation of Definition~\ref{def:maximum-elimination-map}, we have $k = 2$, $L_1(h) = 2 H(X) - H(X,Y)$, and $L_2(h) = H(Y) - H(X,Y)$. Then $d_{\{x,y\}} = 1$ and $d_S = 0$ for all other $S \subseteq I$, since only $H(X,Y)$ has negative coefficients. Hence $N(h) = H(X,Y)$. Thus $E_1(h) = 2H(X)$ and $E_2(h) = H(Y)$, and so inequality~\eqref{eq:poly-pad-normalization} becomes $H(X,Y) \leq \max\{ 2H(X), H(Y) \}$. Thus $\Shat = ((\{x\},\{x\}),(\{y\}))$, corresponding to the two lists $(X,X)$ and $(Y)$ of message random variables, and $J(I,\Shat) = I \cup \{\kappa, b^1_1, c^1_1, b^1_2, c^1_2, b^2_1, c^2_1\}$. Let $K$, $B^i_j$, and $C^i_j$ denote random variables corresponding to $\kappa$, $b^i_j$, and $c^i_j$, respectively, so that
    \[
        \Lscr_1 = \bigl((X,B^1_1,C^1_1),(X,B^1_2,C^1_2)\bigr)
            \quad\text{and}\quad
        \Lscr_2 = \bigl((Y,B^2_1,C^2_1)\bigr).
    \]
    Furthermore, $\TC(B^1_1,B^1_2) = I(B^1_1;B^1_2)$, while $\TC(B^2_1) = 0$ since $\Lscr_2$ has only one block. Thus the inequality~\eqref{eq:poly-pad-output} becomes
    \[
        H(X,Y) \leq H(K)
            \enspace+\enspace
        \underbrace{T_K(X,B^1_1,C^1_1) + T_K(X,B^1_2,C^1_2) + I(B^1_1;B^1_2)}_{\Delta(K,\Lscr_1)}
            \enspace+\enspace
        \underbrace{T_K(Y,B^2_1,C^2_1)}_{\Delta(K,\Lscr_2)}. 
    \]
    We now show how an entropy function over $I$ violating $\Phi$ can be used to construct an entropy function over $J(I,\Shat)$ violating~\eqref{eq:poly-pad-output}. Consider the entropy function $h$ on $I$ induced by a fair coin flip for the value of $X$ and an independent, uniform two-bit string for $Y$. Then $H(X) = 1$, $H(Y) = 2$, and $H(X,Y) = 3$; this violates our derived specialization of \eqref{eq:poly-pad-normalization} for $\Phi$ since $H(X,Y) = 3 > 2 = \max\{ 2H(X), H(Y) \}$, and thus violates $\Phi$.

    We now extend $h$ to an entropic function $h'$ violating $F(\Phi)$. For this, let $e_X$ and $e_Y$ be the identity encodings for $X$ and $Y$. The lists $(X,X)$ and $(Y)$ both have encoded length two. Let $K = (K_1,K_2)$ be a uniform two-bit key independent of $(X,Y)$. For the remaining block and ciphertext indices, we set $B^1_j = K_j$ and $C^1_j = X \oplus K_j$ for $j \in \{ 1,2 \}$. We set $B^2_1 = K$ and $C^2_1 = Y \oplus K$. Let $h'$ be the entropy function determined by this family over $J(I,\Shat)$. It agrees with $h$ on every subset of $I$. These choices give a shared-key encryption scheme, and so the list penalties evaluate to $0$. Hence $h'$ violates $F(\Phi)$, since $H(X,Y)=3>2=H(K)$.
\end{example}

Example~\ref{ex:maximum-elimination-map} provides intuition for constructing a violating entropic function for $F(\Phi)$ whenever one exists for $\Phi$. However, the above construction depends on the fact that the longest encoded list has length less than $N(h)$. For an arbitrary violating distribution, a message $M$ can require substantially more than $H(M)$ bits to encode. By~\cite[Lemma~4.11]{abokhamis2021bag}, for any invalid max-information inequality $\Phi$ and any $d > 0$, there is an entropic function $h$ violating $\Phi$ satisfying $N(h) - \max_{1 \leq i \leq k} E_i(h) > d$ which is induced by a distribution whose marginals are uniform on their supports. Choosing $d > \max_{1 \leq i \leq k} n_i$, we can round each message entropy up to a whole number of bits without exhausting the gap. By uniformity, this many bits suffice to encode the message. This enables us to encrypt the lists as in Example~\ref{ex:maximum-elimination-map} to obtain $H(K) < N(h)$ with zero penalty terms for all lists, yielding an extension $h'$ violating $F(\Phi)$. Conversely, given a violating entropic function for $F(\Phi)$, the penalty bound ensures that restricting it to subsets of $I$ produces a violating entropic function for $\Phi$. Appendix~\ref{app:maximum-elimination} proves both directions and that $F$ is computable in polynomial time.

\begin{theorem}
    \label{thm:poly-max-iip}
    The map $F$ in Definition~\ref{def:maximum-elimination-map} is a polynomial-time reduction from $\UnaryMaxIIP$ to $\UnaryIIP$. Consequently, $\MaxIIP \leq_p \IIP$.
\end{theorem}

\section{From information inequalities to hierarchical right queries}
\label{sec:hierarchical-right}

In this section, given an information inequality $\Psi$ of the form $0 \leq L(h) = \sum_{S \subseteq I} c_S h(S)$ with unary coefficients, we will construct an acyclic query $Q_\Psi$ and a self-join-free hierarchical query $P_\Psi$ such that $Q_\Psi \contained P_\Psi$ if and only if the information inequality is valid. We choose atoms of $P_\Psi$ using the containment criterion of Lemma~\ref{lem:poly-fixed-tree}. To evaluate $(E_D\circ\varphi)(h)$ in~\eqref{eq:poly-tree-score}, we add the entropy of the image of each bag of $D$ and subtract the entropy of the image of the intersection along each edge. More precisely, let $U$ be the union of the subsets of $I$ which have nonzero coefficients. A bag with image $S$ contributes $h(S)$. If two adjacent bags both have image $U$ and their intersection has image $S$, the two bags and their common edge contribute $2h(U) - h(S)$. Thus when $c_S < 0$, using $\card{c_S}$ such pairs gives the term $c_S h(S)$. The additional $2 h(U)$ per pair determines how many copies of $U$ we use in $Q_\Psi$.

\begin{lemma}
    \label{lem:poly-scalar}
    $\UnaryIIP \leq_p \BagCQC{\Ascr}{\Hscr_{\SJF}}$.
\end{lemma}
\begin{proof}
    For $S \subseteq U$, an atom on $S$ has one argument for each $i \in S$, in the order inherited from $I$; we call an atom on $U$ \emph{full}. Assume for now that $U \neq \emptyset$. Begin $P_\Psi$ with one full atom. For each nonempty $S \subseteq I$ with $c_S > 0$, add $c_S$ atoms on $S$ to $P_\Psi$. For each nonempty $S$ with $c_S < 0$, add $\card{c_S}$ pairs of full atoms to $P_\Psi$. Start with a distinct variable for each argument occurrence in $P_\Psi$. In each pair for $S$, identify the two variables at position $i$ for each $i \in S$. Make no other identifications, and give each atom of $P_\Psi$ its own relation symbol. Thus the initial atom, each atom for a positive coefficient, and each pair for a negative coefficient form separate connected components.

    To construct $Q_\Psi$, let $m = 1 + 2 \sum_{S \neq \emptyset, c_S < 0} \card{c_S}$, counting the initial atom and the two atoms in each pair for a negative coefficient. Take $m$ pairwise disjoint sets of fresh variables $U_j = \{x_{j,i}:i\in U\}$, one for each $1 \leq j \leq m$. For each atom of $P_\Psi$ and each $j$, put in $Q_\Psi$ the atom with the same relation symbol obtained by replacing the argument at position $i$ with $x_{j,i}$ for every position of that atom.

    The term on $\emptyset$ contributes zero since $h(\emptyset)=0$. Restricting a family on $I$ to $U$ preserves the value of $L$, and any family on $U$ extends to $I$ by taking the remaining random variables to be constant. Hence it suffices to check $\Psi$ on $U$. If $U = \emptyset$, then $L$ is identically zero. In this case take $Q_\Psi = P_\Psi$ to have body $\{ R(x) \}$, so containment holds.

    Suppose that $U \neq \emptyset$. By construction $P_\Psi$ is self-join-free. It is hierarchical because the atom sets of any two variables in the same component are singletons or the whole pair, hence are nested or disjoint. Variables in different components have disjoint atom sets. For a join tree of $Q_\Psi$, in each copy $j$ attach every other atom to the copy of the initial full atom, and link these $m$ full atoms in a path. Each variable $x_{j,i}$ occurs only in copy $j$ and occurs in its full atom, so the nodes containing it are connected. Finally, both $m$ and the number of atoms of $P_\Psi$ are at most $1+2\sum_{S\ne\emptyset}\card{c_S}$. Each atom has at most $\card{U}$ arguments and $Q_\Psi$ contains $m$ images of each atom of $P_\Psi$, so the construction takes polynomial time in the unary input.

    For a join tree $D_\Psi$ of $P_\Psi$, join the two atoms of each pair. Attach one atom of each pair and every atom added for a positive coefficient to the initial atom. The latter edges have empty bag intersections. Any variable occurring twice occurs in the two adjacent atoms of its pair, so this is a join tree. For a homomorphism $\varphi: P_\Psi \to Q_\Psi$, the image of each atom determines a copy $j$, since its symbol occurs exactly once per copy. This choice forces the variable at each position $i$ to map to $x_{j,i}$. The two atoms of a pair must choose the same $j$, since they share a variable at every position in the nonempty set $S$ and the $U_j$ are disjoint. Conversely, any choice of one copy per component defines a homomorphism by these position maps, since the variables shared within a pair occur at the same positions and distinct components have disjoint variables.

    Fix $h' \in \entropic{\var(Q_\Psi)}$. For $S \subseteq U$, set $h_j(S) = h'(\{ x_{j,i}:i\in S \})$, so that $h_j$ is entropic on $U$. Consider a component mapped to copy $j$. In~\eqref{eq:poly-tree-score}, an atom added for $c_S > 0$ contributes $h_j(S)$. In a pair added for $c_S < 0$, each bag has image $U_j$, while the variables shared by the two atoms have image $\{ x_{j,i}:i\in S \}$. The pair therefore contributes $2 h_j(U) - h_j(S)$. The initial atom contributes $h_j(U)$ when mapped to copy $j$, and each edge between components contributes zero. In particular, let $\varphi_j$ map every component to copy $j$. Counting the initial atom and the two bags per pair gives $m h_j(U)$, and the remaining terms sum to $\sum_{S\subseteq U} c_S h_j(S) = L(h_j)$. Thus
    \begin{equation}
        \label{eq:poly-scalar-bound}
        (E_{D_\Psi} \circ \varphi_j)(h') = m h_j(U) + L(h_j).
    \end{equation}

    Suppose first that $\Psi$ is valid. For the given $h'$, choose $j$ maximizing $h_j(U)$. Since $\var(Q_\Psi)$ is the union of the $U_\ell$, the chain rule and conditioning give $h'(\var(Q_\Psi)) \leq \sum_{\ell=1}^m h_\ell(U) \leq m h_j(U)$. Validity gives $L(h_j) \geq 0$, so by~\eqref{eq:poly-scalar-bound} the homomorphism $\varphi_j$ satisfies $h'(\var(Q_\Psi)) \leq (E_{D_\Psi} \circ \varphi_j)(h')$. Since $h'$ was arbitrary, Lemma~\ref{lem:poly-fixed-tree} gives $Q_\Psi \contained P_\Psi$.

    Conversely, suppose $\Psi$ is invalid, and choose a jointly distributed tuple $(X_i)_{i \in U}$ whose entropy function $h$ satisfies $L(h) < 0$. Take $m$ independent copies of this tuple, indexing the $i$th coordinate of copy $j$ by $x_{j,i}$. Their joint entropy function $h'$ satisfies $h_j = h$ for every $j$ and $h'(\var(Q_\Psi)) = m h(U)$ by independence of the tuples. Now fix any $\varphi \in \Hom(P_\Psi,Q_\Psi)$. Even if $\varphi$ chooses different copies for different components, each component makes the same contribution as under $\varphi_1$, since all the $h_j$ agree. Hence by~\eqref{eq:poly-scalar-bound}, $(E_{D_\Psi}\circ \varphi)(h') = m h(U) + L(h) < h'(\var(Q_\Psi))$. This $h'$ violates~\eqref{eq:poly-criterion}, so $Q_\Psi \not\contained P_\Psi$ by Lemma~\ref{lem:poly-fixed-tree}.
\end{proof}

\begin{corollary}
    \label{cor:poly-iip-hierarchical}
    $\IIP \leq_p \BagCQC{\Ascr}{\Hscr_{\SJF}} \leq_p \ArSJFH \leq_p \ArH$.
\end{corollary}
\begin{proof}
    An $\IIP$ instance can obviously be interpreted as a $\MaxIIP$ instance. By Corollary~\ref{cor:poly-small-mass} and Theorem~\ref{thm:poly-max-iip}, we can compute an equivalent $\UnaryIIP$ instance in polynomial time. Using Lemma~\ref{lem:poly-scalar}, we obtain an instance of $\BagCQC{\Ascr}{\Hscr_{\SJF}}$. The remaining reductions are inclusions.
\end{proof}

\section{Conclusion}
\label{sec:conclusion}

Our results establish $\HAr$ as a new decidable fragment of bag-set conjunctive query containment, and they provide a substantial syntactic simplification of both the database-theoretic and information-theoretic perspectives on the $\ArAc$ problem. By our results, to show decidability of all of $\ArAc$ or $\MaxIIP$, it suffices to show that $\BagCQC{\Ascr}{\Hscr_{\SJF}}$ or $\IIP$ is decidable. It is worth noting that both of our main results extend to queries containing constants and output variables; we omit the proof of this in the interest of space.

We use the sufficiency criterion of Theorem~\ref{thm:har-akns}, from~\cite{abokhamis2021bag}, to show that when a $\HAr$ instance admits a separator, it admits a separator among the \emph{branching databases} for the contained query (Theorem~\ref{thm:har-core} and Lemma~\ref{lem:har-feasible}). The linear program~\eqref{eq:har-lp} is used to determine the existence of a separator within this class. Abstractly, this decidability proof proceeds in two stages: it finds a class which is \emph{complete} for the fragment in the sense that when a separator exists, it exists within the class; and then shows that \emph{search} for separators within that class is decidable. This suggests a general approach for deciding other fragments of $\BagCQC$.

\bibliographystyle{admin/ACM-Reference-Format}
\bibliography{admin/bib}

@book{abiteboul1995foundations,
  author       = {Serge Abiteboul and
                  Richard Hull and
                  Victor Vianu},
  title        = {Foundations of Databases},
  publisher    = {Addison-Wesley},
  year         = {1995},
  url          = {http://webdam.inria.fr/Alice/},
  isbn         = {0-201-53771-0},
  bibsource    = {dblp computer science bibliography, https://dblp.org}
}

@inproceedings{abokhamis2020decision,
  author       = {Mahmoud Abo Khamis and
                  Phokion G. Kolaitis and
                  Hung Q. Ngo and
                  Dan Suciu},
  editor       = {Artur Czumaj and
                  Anuj Dawar and
                  Emanuela Merelli},
  title        = {Decision Problems in Information Theory},
  booktitle    = {47th International Colloquium on Automata, Languages, and Programming,
                  {ICALP} 2020, Saarbr{\"{u}}cken, Germany (Virtual Conference),
                  July 8-11, 2020},
  series       = {LIPIcs},
  volume       = {168},
  pages        = {106:1--106:20},
  publisher    = {Schloss Dagstuhl - Leibniz-Zentrum f{\"{u}}r Informatik},
  year         = {2020},
  url          = {https://doi.org/10.4230/LIPIcs.ICALP.2020.106},
  doi          = {10.4230/LIPICS.ICALP.2020.106},
  bibsource    = {dblp computer science bibliography, https://dblp.org}
}

@article{abokhamis2021bag,
  author       = {Mahmoud Abo Khamis and
                  Phokion G. Kolaitis and
                  Hung Q. Ngo and
                  Dan Suciu},
  title        = {Bag Query Containment and Information Theory},
  journal      = {{ACM} Trans. Database Syst.},
  volume       = {46},
  number       = {3},
  pages        = {12:1--12:39},
  year         = {2021},
  url          = {https://doi.org/10.1145/3472391},
  doi          = {10.1145/3472391},
  bibsource    = {dblp computer science bibliography, https://dblp.org}
}

@article{abokhamis2025unifying,
  author       = {Mahmoud Abo Khamis and
                  Jesse Comer and
                  Phokion G. Kolaitis and
                  Sudeepa Roy and
                  Val Tannen},
  title        = {A Unifying Algorithm for Hierarchical Queries},
  journal      = {Proc. {ACM} Manag. Data},
  volume       = {3},
  number       = {5},
  pages        = {274:1--274:22},
  year         = {2025},
  url          = {https://doi.org/10.1145/3767710},
  doi          = {10.1145/3767710},
  bibsource    = {dblp computer science bibliography, https://dblp.org}
}

@article{afrati2010query,
  author       = {Foto N. Afrati and
                  Matthew Damigos and
                  Manolis Gergatsoulis},
  title        = {Query containment under bag and bag-set semantics},
  journal      = {Inf. Process. Lett.},
  volume       = {110},
  number       = {10},
  pages        = {360--369},
  year         = {2010},
  url          = {https://doi.org/10.1016/j.ipl.2010.02.017},
  doi          = {10.1016/J.IPL.2010.02.017},
  bibsource    = {dblp computer science bibliography, https://dblp.org}
}

@inproceedings{chandra1977optimal,
  author       = {Ashok K. Chandra and
                  Philip M. Merlin},
  editor       = {John E. Hopcroft and
                  Emily P. Friedman and
                  Michael A. Harrison},
  title        = {Optimal Implementation of Conjunctive Queries in Relational Data Bases},
  booktitle    = {Proceedings of the 9th Annual {ACM} Symposium on Theory of Computing,
                  May 4-6, 1977, Boulder, Colorado, {USA}},
  pages        = {77--90},
  publisher    = {{ACM}},
  year         = {1977},
  url          = {https://doi.org/10.1145/800105.803397},
  doi          = {10.1145/800105.803397},
  bibsource    = {dblp computer science bibliography, https://dblp.org}
}

@inproceedings{chaudhuri1993optimization,
  author       = {Surajit Chaudhuri and
                  Moshe Y. Vardi},
  editor       = {Catriel Beeri},
  title        = {Optimization of \emph{Real} Conjunctive Queries},
  booktitle    = {Proceedings of the Twelfth {ACM} {SIGACT-SIGMOD-SIGART} Symposium
                  on Principles of Database Systems, May 25-28, 1993, Washington, DC,
                  {USA}},
  pages        = {59--70},
  publisher    = {{ACM} Press},
  year         = {1993},
  url          = {https://doi.org/10.1145/153850.153856},
  doi          = {10.1145/153850.153856},
  bibsource    = {dblp computer science bibliography, https://dblp.org}
}

@book{cover2006elements,
  author       = {Thomas M. Cover and
                  Joy A. Thomas},
  title        = {Elements of information theory {(2.} ed.)},
  publisher    = {Wiley},
  year         = {2006},
  url          = {http://www.elementsofinformationtheory.com/},
  isbn         = {978-0-471-24195-9},
  bibsource    = {dblp computer science bibliography, https://dblp.org}
}

@article{dalvi2009probabilistic,
  author       = {Nilesh N. Dalvi and
                  Christopher R{\'{e}} and
                  Dan Suciu},
  title        = {Probabilistic databases: diamonds in the dirt},
  journal      = {Commun. {ACM}},
  volume       = {52},
  number       = {7},
  pages        = {86--94},
  year         = {2009},
  url          = {https://doi.org/10.1145/1538788.1538810},
  doi          = {10.1145/1538788.1538810},
  bibsource    = {dblp computer science bibliography, https://dblp.org}
}

@article{dalvi2012dichotomy,
  author       = {Nilesh N. Dalvi and
                  Dan Suciu},
  title        = {The dichotomy of probabilistic inference for unions of conjunctive
                  queries},
  journal      = {J. {ACM}},
  volume       = {59},
  number       = {6},
  pages        = {30:1--30:87},
  year         = {2012},
  url          = {https://doi.org/10.1145/2395116.2395119},
  doi          = {10.1145/2395116.2395119},
  bibsource    = {dblp computer science bibliography, https://dblp.org}
}

@article{fagin1983degrees,
  author       = {Ronald Fagin},
  title        = {Degrees of Acyclicity for Hypergraphs and Relational Database Schemes},
  journal      = {J. {ACM}},
  volume       = {30},
  number       = {3},
  pages        = {514--550},
  year         = {1983},
  url          = {https://doi.org/10.1145/2402.322390},
  doi          = {10.1145/2402.322390},
  bibsource    = {dblp computer science bibliography, https://dblp.org}
}

@article{halevy2001answering,
  author       = {Alon Y. Halevy},
  title        = {Answering queries using views: {A} survey},
  journal      = {{VLDB} J.},
  volume       = {10},
  number       = {4},
  pages        = {270--294},
  year         = {2001},
  url          = {https://doi.org/10.1007/s007780100054},
  doi          = {10.1007/S007780100054},
  bibsource    = {dblp computer science bibliography, https://dblp.org}
}

@article{ionnidis1995containment,
  author       = {Yannis E. Ioannidis and
                  Raghu Ramakrishnan},
  title        = {Containment of Conjunctive Queries: Beyond Relations as Sets},
  journal      = {{ACM} Trans. Database Syst.},
  volume       = {20},
  number       = {3},
  pages        = {288--324},
  year         = {1995},
  url          = {https://doi.org/10.1145/211414.211419},
  doi          = {10.1145/211414.211419},
  bibsource    = {dblp computer science bibliography, https://dblp.org}
}

@inproceedings{jayram2006containment,
  author       = {T. S. Jayram and
                  Phokion G. Kolaitis and
                  Erik Vee},
  editor       = {Stijn Vansummeren},
  title        = {The containment problem for {REAL} conjunctive queries with inequalities},
  booktitle    = {Proceedings of the Twenty-Fifth {ACM} {SIGACT-SIGMOD-SIGART} Symposium
                  on Principles of Database Systems, June 26-28, 2006, Chicago, Illinois,
                  {USA}},
  pages        = {80--89},
  publisher    = {{ACM}},
  year         = {2006},
  url          = {https://doi.org/10.1145/1142351.1142363},
  doi          = {10.1145/1142351.1142363},
  bibsource    = {dblp computer science bibliography, https://dblp.org}
}

@article{kopparty2011homomorphism,
  author       = {Swastik Kopparty and
                  Benjamin Rossman},
  title        = {The homomorphism domination exponent},
  journal      = {Eur. J. Comb.},
  volume       = {32},
  number       = {7},
  pages        = {1097--1114},
  year         = {2011},
  url          = {https://doi.org/10.1016/j.ejc.2011.03.009},
  doi          = {10.1016/J.EJC.2011.03.009},
  bibsource    = {dblp computer science bibliography, https://dblp.org}
}

@article{konstantinidis2026attacking,
  author       = {George Konstantinidis and
                  Xinzhuo Li and
                  Fabio Mogavero},
  title        = {Attacking Diophantus: Special Cases of Bag Containment},
  journal      = {CoRR},
  volume       = {abs/2609.30956},
  year         = {2026},
  url          = {https://doi.org/10.48550/arXiv.2609.30956},
  doi          = {10.48550/ARXIV.2609.30956},
  eprinttype   = {arXiv},
  eprint       = {2609.30956},
  bibsource    = {dblp computer science bibliography, https://dblp.org}
}

@book{libkin2004elements,
  author       = {Leonid Libkin},
  title        = {Elements of Finite Model Theory},
  series       = {Texts in Theoretical Computer Science. An {EATCS} Series},
  publisher    = {Springer},
  year         = {2004},
  url          = {http://www.cs.toronto.edu/\%7Elibkin/fmt},
  doi          = {10.1007/978-3-662-07003-1},
  isbn         = {3-540-21202-7},
  bibsource    = {dblp computer science bibliography, https://dblp.org}
}

@article{livshits2021shapley,
  author       = {Ester Livshits and
                  Leopoldo E. Bertossi and
                  Benny Kimelfeld and
                  Moshe Sebag},
  title        = {The Shapley Value of Tuples in Query Answering},
  journal      = {Log. Methods Comput. Sci.},
  volume       = {17},
  number       = {3},
  year         = {2021},
  url          = {https://doi.org/10.46298/lmcs-17(3:22)2021},
  doi          = {10.46298/LMCS-17(3:22)2021},
  bibsource    = {dblp computer science bibliography, https://dblp.org}
}

@article{sagiv1980equivalences,
  author       = {Yehoshua Sagiv and
                  Mihalis Yannakakis},
  title        = {Equivalences Among Relational Expressions with the Union and Difference
                  Operators},
  journal      = {J. {ACM}},
  volume       = {27},
  number       = {4},
  pages        = {633--655},
  year         = {1980},
  url          = {https://doi.org/10.1145/322217.322221},
  doi          = {10.1145/322217.322221},
  bibsource    = {dblp computer science bibliography, https://dblp.org}
}

@book{schrijver1999theory,
  author       = {Alexander Schrijver},
  title        = {Theory of linear and integer programming},
  series       = {Wiley-Interscience series in discrete mathematics and optimization},
  publisher    = {Wiley},
  year         = {1999},
  isbn         = {978-0-471-98232-6},
  bibsource    = {dblp computer science bibliography, https://dblp.org}
}

@article{shannon1949communication,
  author       = {Claude E. Shannon},
  title        = {Communication theory of secrecy systems},
  journal      = {Bell Syst. Tech. J.},
  volume       = {28},
  number       = {4},
  pages        = {656--715},
  year         = {1949},
  url          = {https://doi.org/10.1002/j.1538-7305.1949.tb00928.x},
  doi          = {10.1002/J.1538-7305.1949.TB00928.X},
  bibsource    = {dblp computer science bibliography, https://dblp.org}
}

@inproceedings{suciu2023applications,
  author       = {Dan Suciu},
  title        = {Applications of Information Inequalities to Database Theory Problems},
  booktitle    = {38th Annual {ACM/IEEE} Symposium on Logic in Computer Science, {LICS}
                  2023, Boston, MA, USA, June 26-29, 2023},
  pages        = {1--30},
  publisher    = {{IEEE}},
  year         = {2023},
  url          = {https://doi.org/10.1109/LICS56636.2023.10175769},
  doi          = {10.1109/LICS56636.2023.10175769},
  bibsource    = {dblp computer science bibliography, https://dblp.org}
}

@article{tarjan1984simple,
  author       = {Robert Endre Tarjan and
                  Mihalis Yannakakis},
  title        = {Simple Linear-Time Algorithms to Test Chordality of Graphs, Test Acyclicity
                  of Hypergraphs, and Selectively Reduce Acyclic Hypergraphs},
  journal      = {{SIAM} J. Comput.},
  volume       = {13},
  number       = {3},
  pages        = {566--579},
  year         = {1984},
  url          = {https://doi.org/10.1137/0213035},
  doi          = {10.1137/0213035},
  bibsource    = {dblp computer science bibliography, https://dblp.org}
}

@article{ullman2000information,
  author       = {Jeffrey D. Ullman},
  title        = {Information integration using logical views},
  journal      = {Theor. Comput. Sci.},
  volume       = {239},
  number       = {2},
  pages        = {189--210},
  year         = {2000},
  url          = {https://doi.org/10.1016/S0304-3975(99)00219-4},
  doi          = {10.1016/S0304-3975(99)00219-4},
  bibsource    = {dblp computer science bibliography, https://dblp.org}
}

@inproceedings{yannakakis1981algorithms,
  author       = {Mihalis Yannakakis},
  title        = {Algorithms for Acyclic Database Schemes},
  booktitle    = {Very Large Data Bases, 7th International Conference, September 9-11,
                  1981, Cannes, France, Proceedings},
  pages        = {82--94},
  publisher    = {{IEEE} Computer Society},
  year         = {1981},
  bibsource    = {dblp computer science bibliography, https://dblp.org}
}

\clearpage
\appendix
\section{Missing proofs for Section~\ref*{sec:hierarchical-containment}}
\label{app:hierarchical-containment}

\begin{proof}[Proof of Lemma~\ref{lem:har-count}]
Observe that in a branching database $B_Q(\bvec)$, every copy $\pair{x}{\ivec}$ as defined in Definition~\ref{def:branching-db} occurs in some fact in $B_Q(\bvec)$. To see this, observe that $x$ must occur in some atom $\alpha \in \body(Q)$. We can extend $\ivec$ to an index vector $\ivec'$ for $\low_Q(\alpha)$ over $\bvec$, in which case $\pair{x}{\ivec}$ occurs in the atom $\alpha^{\ivec'}$. This observation ensures that the projection is well-defined.

Let $P$, $Q$ be constant-free Boolean CQs with $Q$ hierarchical, and let $\bvec = (b_x)_{x \in \var(Q)}$ be a vector of positive integers. For $\varphi \in \Hom(P,Q)$, define
\[
    \Hom_\varphi(P,B_Q(\bvec))
    = \{f \in \Hom(P,B_Q(\bvec)) : \pi_Q^{\bvec} \circ f = \varphi\}.
\]

We begin by proving the following claim. For every $\varphi \in \Hom(P,Q)$, with $c_\varphi(x)$ defined by~\eqref{eq:har-coefficients}, we have
    \[
        \card{\Hom_\varphi(P,B_Q(\bvec))}
        = \prod_{x \in \var(Q)} b_x^{c_\varphi(x)}.
    \]

Fix an arbitrary $\varphi \in \Hom(P,Q)$.

Recall that $G_P$ denotes the Gaifman graph of a CQ $P$. An \emph{index-vector family} for $\varphi$ over $\bvec$ is a family $(\ivec^y)_{y \in \var(P)}$, where $\ivec^y$ is an index vector for $\varphi(y)$ over $\bvec$. We call an index-vector family \emph{compatible} if, for all $(y, z) \in E(G_P)$ and all $x \in \var(Q)$, we have
\[
    x \in \path_Q(\varphi(y)) \cap \path_Q(\varphi(z))
    \quad\implies\quad
    \iota^y_x = \iota^{z}_x.
\]
We write $\Iscr_\varphi(\bvec)$ to denote the set of compatible index-vector families for $\varphi$ over $\bvec$.

Let $P$, $Q$ be constant-free Boolean CQs with $Q$ hierarchical, let $\bvec = (b_x)_{x \in \var(Q)}$ be a vector of positive integers, and fix $\varphi \in \Hom(P,Q)$. The map $\Theta: \Hom_\varphi(P,B_Q(\bvec)) \to \Iscr_\varphi(\bvec)$ given by $f \mapsto (\ivec^y)_{y \in \var(P)}$, where $\ivec^y$ is the unique index vector for $\varphi(y)$ over $\bvec$ satisfying $f(y) = \pair{\varphi(y)}{\ivec^y}$, is bijective.

    To see that $\Theta$ is well-defined, first observe that such a unique index vector for $\varphi(y)$ over $\bvec$ exists for each $y \in \var(P)$ by the construction of $\pi^\bvec_Q$. Second, we must show that $\Theta(f)$ is a compatible index-vector family. For this, suppose that $(y,z) \in E(G_P)$ and let $x \in \path_Q(\varphi(y)) \cap \path_Q(\varphi(z))$. Since $(y,z) \in E(G_P)$, there is an atom $\beta \in \body(P)$ with $y, z \in \var(\beta)$. Since $f$ and $\varphi$ are homomorphisms, $f(\beta) \in B_Q(\bvec)$ and $\varphi(\beta) \in \body(Q)$. By the construction of $B_Q(\bvec)$ (see Definition~\ref{def:branching-db}), there exists an atom $\alpha \in \body(Q)$ and an index vector $\ivec$ for $\low_Q(\alpha)$ with $f(\beta) = \alpha^\ivec$. Hence $\alpha = \pi^\bvec_Q(\alpha^\ivec) = \pi^\bvec_Q(f(\beta)) = \varphi(\beta)$. Thus $\ivec^y$ and $\ivec^{z}$ are prefixes of $\ivec$, and so $\iota^y_x = \iota^{z}_x$. Therefore, $\Theta(f)$ is well-defined for all $f \in \Hom_\varphi(P,B_Q(\bvec))$.

    Now it remains only to show that $\Theta$ is bijective. For injectivity, observe that if $\Theta(f) = \Theta(g)$, then we have $f(y) = \langle \varphi(y), \ivec^y \rangle = g(y)$ for all $y \in \var(P)$, and hence $f = g$. For surjectivity, suppose that $(\ivec^y)_{y \in \var(P)} \in \Iscr_\varphi(\bvec)$. Consider the function $f: \var(P) \to \dom(B_Q(\bvec))$ such that $f(y) = \langle \varphi(y), \ivec^y \rangle$. The map $f$ is well-defined since $\langle \varphi(y), \ivec^y \rangle$ must occur in some fact of $B_Q(\bvec)$. Furthermore, $\pi^\bvec_Q(f(y)) = \varphi(y)$ for all $y \in \var(P)$, and so $\pi^\bvec_Q \circ f = \varphi$. It remains to show that $f \in \Hom_\varphi(P,B_Q(\bvec))$. For this, suppose that $\beta \in \body(P)$. By Proposition~\ref{prop:har-forest}, we have $\var(\varphi(\beta)) = \path_Q(\low_Q(\varphi(\beta)))$. Furthermore, there exists some variable $y \in \var(\beta)$ such that $\varphi(y) = \low_Q(\varphi(\beta))$. Hence $\ivec^y$ is an index vector for $\low_Q(\varphi(\beta))$ over $\bvec$, so $\varphi(\beta)^{\ivec^y} \in B_Q(\bvec)$.

    To complete the argument that $f$ is a homomorphism, we now show that $f(\beta) = \varphi(\beta)^{\ivec^y}$. To see this, let $z \in \var(\beta)$. Since $\varphi(z) \in \var(\varphi(\beta)) = \path_Q(\low_Q(\varphi(\beta)))$, we have that $\path_Q(\varphi(z)) \subseteq \path_Q(\low_Q(\varphi(\beta)))$. If $y = z$, then clearly $\ivec^{z} = \ivec^{y} = \ivec^{y}[\varphi(z)]$, since $\varphi(z) = \varphi(y) = \low_Q(\varphi(\beta))$ and $y \in \var(\beta)$. If $y \neq z$, then $(y,z) \in E(G_P)$, and so by compatibility, we have that $\iota^{z}_x = \iota^y_x$ for all $x \in \path_Q(\varphi(z))$, which again implies that $\ivec^{z} = \ivec^y[\varphi(z)]$. Thus we have for all $z \in \var(\beta)$ that $f(z) = \langle \varphi(z), \ivec^{z} \rangle = \langle \varphi(z), \ivec^y[\varphi(z)] \rangle$. For the $i^{th}$ argument $y_i$ of $\beta$, we have that $f(y_i) = \langle \varphi(y_i), \ivec^{y_i} \rangle$, and by the definition of $B_Q(\bvec)$, we have that the $i^{th}$ argument of $\varphi(\beta)^{\ivec^{y}}$ is $\langle \varphi(y_i), \ivec^{y}[\varphi(y_i)] \rangle$. Then by the preceding argument, we have that $f(\beta) = \varphi(\beta)^{\ivec^y}$. Hence $f \in \Hom_\varphi(P,B_Q(\bvec))$, and so $\Theta$ is surjective.

    By the bijection just constructed, it suffices to show that there are exactly $\prod_{x \in \var(Q)} b_x^{c_\varphi(x)}$ compatible index vector families in $\Iscr_\varphi(\bvec)$. To prove that this is an upper bound on $\card{\Iscr_\varphi(\bvec)}$, fix an arbitrary $x \in \var(Q)$. Let $(\ivec^y)_{y \in \var(P)}$ be an index-vector family in $\Iscr_\varphi(\bvec)$. For each $y \in \var(P)$,
    \[
        \ivec^y ~\text{has an $x$-coordinate}
            \quad\iff\quad
        x \in \path_Q(\varphi(y))
            \quad\iff\quad
        y \in \varphi^{-1}(\desc_Q(x)).
    \]
    By compatibility, if $y$ and $z$ occur in the same connected component of $G_P[\varphi^{-1}(\desc_Q(x))]$, then $\iota^y_x = \iota^{z}_x$. Hence, for each $C \in \CC(G_P[\varphi^{-1}(\desc_Q(x))])$, there exists a single value $\iota^C_x \in [b_x]$ such that $\iota^y_x = \iota^C_x$ for all $y \in C$. Thus there are exactly $b_x^{c_\varphi(x)}$ ways to specify the values $\iota^C_x$ for all components in $\CC(G_P[\varphi^{-1}(\desc_Q(x))])$. Hence $\card{\Iscr_\varphi(\bvec)} \leq \prod_{x \in \var(Q)} b_x^{c_\varphi(x)}$.

    To establish the lower bound, let $\iota^C_x \in [b_x]$ be arbitrary for every $x \in \var(Q)$ and $C \in \CC(G_P[\varphi^{-1}(\desc_Q(x))])$. Note that there are $\prod_{x \in \var(Q)} b_x^{c_\varphi(x)}$ such choices for the $\iota^C_x$. For each $y \in \var(P)$ and $x \in \path_Q(\varphi(y))$, let $\iota^y_x = \iota^C_x$, where $C$ is the connected component of $G_P[\varphi^{-1}(\desc_Q(x))]$ containing $y$. Thus for each $y \in \var(P)$, we have defined an index vector $\ivec^y$ for $\varphi(y)$ over $\bvec$. We claim that the family $(\ivec^y)_{y \in \var(P)}$ is a compatible index vector family. To see this, fix $(y,z) \in E(G_P)$ and $x \in \var(Q)$ with $x \in \path_Q(\varphi(y)) \cap \path_Q(\varphi(z))$. Then $y$ and $z$ occur in the same connected component $C$ of $G_P[\varphi^{-1}(\desc_Q(x))]$, and so $\iota^y_x = \iota^C_x = \iota^{z}_x$. Thus $(\ivec^y)_{y \in \var(P)}$ is compatible. It follows that $\card{\Iscr_\varphi(\bvec)} \geq \prod_{x \in \var(Q)} b_x^{c_\varphi(x)}$.

    Thus we conclude that $\card{\Iscr_\varphi(\bvec)} = \prod_{x \in \var(Q)} b_x^{c_\varphi(x)}$. Finally, since the sets $\Hom_\varphi(P,B_Q(\bvec))$ are a partition of $\Hom(P,B_Q(\bvec))$, we sum over all $\varphi \in \Hom(P,Q)$, which yields Equation~\ref{eq:har-exact-count}.
\end{proof}

\begin{proof}[Proof of Lemma~\ref{lem:har-feasible}]
    Let $\lambda = \sum_{x \in \var(Q)} r_x$. For each $\varphi \in \Hom(P,Q)$, since $\rvec$ is a solution to~\eqref{eq:har-lp}, we have that $\sum_{x \in \var(Q)} (1 - c_\varphi(x)) r_x \geq1$, and hence $\sum_{x \in \var(Q)} c_\varphi(x) r_x \leq \lambda - 1$. Then for all $\varphi \in \Hom(P,Q)$,
    \[
        \prod_{x \in \var(Q)} (t^{r_x})^{c_\varphi(x)}
            \enspace=\enspace
        t^{\sum_{x \in \var(Q)} c_\varphi(x) r_x}
            \enspace\leq\enspace
        t^{\lambda - 1}.
    \]
    Hence by Lemma~\ref{lem:har-count}, we have $\hom(P,B_Q(\bvec)) \leq \hom(P,Q) (t^{\lambda - 1}) < t^\lambda$. Furthermore, for the identity $\id_Q: Q \to Q$, we have $c_{\id_Q}(x) = 1$ for all $x \in \var(Q)$ because $G_Q[\desc_Q(x)]$ is connected. Hence by Lemma~\ref{lem:har-count}, we obtain
    \[
        \hom(Q,B_Q(\bvec))
            \enspace=\enspace
        \sum_{\varphi \in \Hom(Q,Q)} \prod_{x \in \var(Q)} b_x^{c_\varphi(x)}
            \enspace\geq\enspace
        \prod_{x \in \var(Q)} b_x
            \enspace\geq\enspace
        t^\lambda.
    \]
    Therefore $\hom(P,B_Q(\bvec)) < \hom(Q,B_Q(\bvec))$, and so $B_Q(\bvec)$ separates $Q$ from $P$. Given a rational solution to~\eqref{eq:har-lp}, multiplying by a common positive denominator gives an integral solution, since each homomorphism constraint has right-hand side $1$.
\end{proof}

Let $P$, $Q$ be constant-free Boolean CQs with $Q$ hierarchical, and for $\varphi \in \Hom(P,Q)$, let $c_\varphi(x)$ be as in~\eqref{eq:har-coefficients}.

\begin{lemma}
    \label{lem:har-component-decomposition}
    Let $\varphi \in \Hom(P,Q)$. There is a tree decomposition $(T_\varphi, \chi)$ of $P$ such that, for every $h \in \entropic{\var(Q)}$,
    \begin{equation}
        \label{eq:har-decomposition}
        (E_{T_\varphi,\chi} \circ \varphi)(h)
            =
        \sum_{x \in \var(Q)} c_\varphi(x) h(x \mid \path_Q(x) \setminus \{ x \}).
    \end{equation}
\end{lemma}

\begin{proof}[Proof of Lemma~\ref{lem:har-component-decomposition}]
    Let $\varphi \in \Hom(P,Q)$ be arbitrary; we will use $\varphi$ to construct a tree decomposition of $P$. For each $x \in \var(Q)$, define $U_x = \varphi^{-1}(\desc_Q(x))$ and for each connected component $C$ in $G_P[U_x]$, let $(x,C)$ be a node in $T_\varphi$. Observe that if $y = \parent(x)$ in $F_Q$, then $U_x \subseteq U_y$. Furthermore, every path in $G_P[U_x]$ is also a path in $G_P[U_y]$, and so there exists a unique component $C_y$ of $G_P[U_y]$ which contains $C$. In our tree decomposition, we make $(y,C_y)$ the parent of $(x,C)$. These edges form a rooted forest $T_\varphi$, since each parent step moves one level toward a root of $F_Q$. For $y \in \path_Q(x)$, let $C_y$ denote the unique component at $y$ containing $C$, including $C_x = C$.

    Let $K(x,C) = \{z \in C \mid \varphi(z) = x\}$. If $(x,C)$ is a root, we set $\chi(x,C) = K(x,C)$; otherwise, letting $(y,C_y)$ be its parent, we set $\chi(x,C) = \chi(y,C_y) \cup K(x,C)$. Hence for every node $(x,C)$, we have
    \[
        \chi(x,C) = \bigcup_{y \in \path_Q(x)} K(y,C_y).
    \]

    For every $\alpha \in \body(P)$, some bag contains $\var(\alpha)$. For this, fix an arbitrary $\alpha \in \body(P)$, set $x = \low_Q(\varphi(\alpha))$, and choose some $z \in \var(\alpha)$ mapping to $x$. Let $C$ be its component in $G_P[U_x]$. For any $z' \in \var(\alpha)$, we have by Proposition~\ref{prop:har-forest} that $y = \varphi(z')$ lies on $\path_Q(x)$. Therefore, both $z$ and $z'$ belong to $U_y$. Since $z \in C \subseteq C_y$ and $z'$ either equals $z$ or is adjacent to it in $G_P[U_y]$, we have that $z' \in C_y$. Hence $z' \in K(y,C_y) \subseteq \chi(x,C)$, and so $\var(\alpha) \subseteq \chi(x,C)$.

    We now show that the nodes whose bags contain a variable $z \in \var(P)$ induce a connected subtree of $T_\varphi$. Let $y = \varphi(z)$ and let $C$ be the component of $G_P[U_y]$ containing $z$. The only set of the form $K(x,C')$ containing $z$ is $K(y,C)$, since membership requires both $x = \varphi(z)$ and $z \in C'$. Then by the formula for $\chi$, the nodes whose bags contain $z$ are exactly $(y,C)$ and its descendants, and they induce the subtree rooted at $(y,C)$.

    To evaluate the decomposition, we first show that $\varphi[K(x,C)] = \{ x \}$ at every node. By definition, it suffices to show that $K(x,C)$ is nonempty. For this, choose $z \in C$ and an atom $\beta \in \body(P)$ containing $z$. Since $\varphi(z) \in \desc_Q(x)$, we have by Proposition~\ref{prop:har-forest} that the root path $\var(\varphi(\beta))$ contains $x$. Thus some $z' \in \var(\beta)$ maps to $x$. Both $z$ and $z'$ belong to $U_x$, and they either coincide or are adjacent in $G_P[U_x]$. Hence $z' \in C$, and so $z' \in K(x,C)$.

    Since $\chi(x,C)$ is the union of the sets $K(y,C_y)$ along the root path, and each such set has image $\{ y \}$, we have that
    \[
        \varphi[\chi(x,C)]
            \enspace=\enspace
        \bigcup_{y \in \path_Q(x)} \varphi[K(y,C_y)]
            \enspace=\enspace
        \bigcup_{y \in \path_Q(x)} \{y\}
            \enspace=\enspace
        \path_Q(x).
    \]
    If $(x,C)$ has parent $(y,C_y)$, its bag contains the entire parent bag, and so their intersection is $\chi(y,C_y)$. The image of this intersection is $\path_Q(y) = \path_Q(x)\setminus \{ x \}$. At a root, both $S_{(x,C)}$ and $\path_Q(x) \setminus \{ x \}$ are empty. Hence for every $h \in \entropic{\var(Q)}$, the contribution of $(x,C)$ in~\eqref{eq:poly-tree-score} is
    \[
        h(\path_Q(x)) - h(\path_Q(x) \setminus \{ x \})
           \enspace=\enspace
        h(x \mid \path_Q(x) \setminus \{ x \}),
    \]
    by the definition of conditional entropy. There are $c_\varphi(x)$ components at $x$ by~\eqref{eq:har-coefficients}. Summing the displayed term over these components and then over $x$ gives~\eqref{eq:har-decomposition}.
\end{proof}

\begin{proof}[Proof of Lemma~\ref{lem:har-infeasible}]
    Assume~\eqref{eq:har-lp} is infeasible. This implies that $\Hom(P,Q) \neq \emptyset$, because otherwise $(0)_{x \in \var(Q)}$ would be a feasible solution. Fix an arbitrary $h \in \entropic{\var(Q)}$ and let $\rvec = (r_x)_{x \in \var(Q)}$ with $r_x = h( x \mid \path_Q(x) \setminus \{ x \})$; by nonnegativity of conditional entropy, each $r_x$ is nonnegative. We now claim that there exists some $\varphi \in \Hom(P,Q)$ such that
    \begin{equation}
        \label{eq:containment-hom}
        \sum_{x \in \var(Q)} c_\varphi(x) r_x \geq \sum_{x \in \var(Q)} r_x.
    \end{equation}
    Suppose otherwise; then $\sum_{x \in \var(Q)} (1 - c_\psi(x))r_x$ is positive for all $\psi \in \Hom(P,Q)$. Hence we can multiply $\rvec$ by a sufficiently large scalar to produce a feasible solution for~\eqref{eq:har-lp}, a contradiction.

    Let $x_1, \hdots, x_d$ be a topological ordering of $F_Q$, with parents preceding their children. By the chain rule, we have $h(\var(Q)) = h(x_1,\hdots,x_d) = \sum_{i=1}^d h(x_i \mid x_1, \hdots, x_{i-1})$. Furthermore, since $(\path_Q(x_i) \setminus \{ x_i \}) \subseteq \{ x_1, \hdots, x_{i-1}\}$, we have by conditioning that
    \[
        h(\var(Q))
            \enspace=\enspace
        \sum_{i=1}^d h(x_i \mid x_1, \hdots, x_{i-1})
            \enspace\leq\enspace
        \sum_{i=1}^d h(x_i \mid \path_Q(x_i) \setminus \{ x_i \}).
    \]
    Then by the definition of the $r_x$, the inequality~\eqref{eq:containment-hom}, and Lemma~\ref{lem:har-component-decomposition} we obtain
    \[
        h(\var(Q))
            \enspace\leq\enspace
        \sum_{x \in \var(Q)} r_x
            \enspace\leq\enspace
        \sum_{x \in \var(Q)} c_\varphi(x) r_x
            \enspace=\enspace
        (E_{T_\varphi,\chi} \circ \varphi)(h).
    \]
    Therefore, by Theorem~\ref{thm:har-akns}, we have $Q \contained P$.
\end{proof}

\begin{proof}[$\NP$-hardness in Theorem~\ref{thm:har-np}]
    We will adapt the reduction from graph $3$-colorability used in~\cite[Theorem~6.3]{konstantinidis2026attacking}. Let $Q$ consist of the six atoms of the form $E(x_i,x_j,x_k)$, one for each permutation $(i,j,k)$ of the tuple $(1,2,3)$. Since every variable has the same atom set, $Q$ is hierarchical. Now let $G$ be an undirected graph; we may assume without loss of generality that $G$ has a nonempty edge set and no isolated vertices. Choose an arbitrary orientation of the edges of $G$. For an edge $e = (u,v)$, we include $E(y_u,y_v,z_e)$ in $P_G$, with one variable $y_u$ for each remaining vertex, and a separate variable $z_e$ for each edge. Finally, consider the $\HAr$ input $(Q,Q \land P_G)$, which can clearly be computed in time polynomial in the size of $G$.

    We claim that if $G$ is $3$-colorable, then there exists some $\varphi \in \Hom(P_G,Q)$. For this, map each variable $y_u$ to the variable of its vertex's color, and each $z_e$ to the variable of the third color on $e$. Then each resulting triple is a permutation of the three variables, and hence corresponds to an atom of $Q$. For every database $\Dscr$, extend each $f \in \Hom(Q,\Dscr)$ by $f \circ \varphi$ on $P_G$. Since restriction to $Q$ yields $f$, this extension is injective, and $Q \contained Q \land P_G$. Conversely, the canonical database $\Dscr_Q$ of $Q$ has three constants representing colors and the six facts are their permutations. Any homomorphism from $Q \land P_G$ to this canonical database assigns different constants to $y_u$ and $y_v$ along each edge, which yields a proper $3$-coloring. If $G$ is not $3$-colorable, then the right query has no homomorphisms to this database, while the canonical assignment from $Q$ entails that $\hom(Q,\Dscr_Q) > 0$. Hence $G$ is 3-colorable if and only if $Q \contained Q \land P_G$.
\end{proof}

\section{Missing proofs for Section~\ref*{sec:containment-circuits}}
\label{app:containment-circuits}

\begin{proof}[Proof of Lemma~\ref{lem:poly-fixed-tree}]
    If \eqref{eq:poly-criterion} holds for every $h\in\entropic{\var(Q)}$, then $Q \contained P$ by Theorem~\ref{thm:har-akns}. Now suppose $Q \contained P$, and let $h \in \entropic{\var(Q)}$ be arbitrary. Let $D=(T,\chi)$ denote the join tree in the statement of the lemma. While there are adjacent nodes $u$ and $v$ in $T$ with $\chi(u) \subseteq \chi(v)$, delete $u$ and put an edge from each of its neighbors (except $v$ itself) to $v$. Each deletion/insertion step removes one node, and so the process halts in at most $\card{V(T)}-1$ steps. We will show that each step preserves the entropy expression for all $\varphi \in \Hom(P,Q)$ and that, upon halting, the bags are exactly the maximal cliques of $G_P$, with each occurring once.

    Consider a single iteration of the above loop, where $u$ is deleted and all neighbors except $v$ are connected to $v$. Let $B = \chi(u)$ and $A = \chi(v)$; then $B \subseteq A$, and so every atom covered at $u$ is still covered at $v$, while the nodes containing each variable still form a connected subtree. Then for any $\varphi \in \Hom(P,Q)$, we have that the deleted bag term $h(\varphi[B])$ in~\eqref{eq:poly-tree-score} cancels out the subtracted edge term $h(\varphi[A\cap B])$. Furthermore, if $w$ is another neighbor of $u$ with bag $C = \chi(w)$, then $A \cap C \subseteq B$ by the connectedness condition for tree decompositions: if $x \in A \cap C$, then the bags at $v$ and $w$ both contain $x$. Before the deletion, the path between them is $v-u-w$, and so the bag $B$ at $u$ must also contain $x$. Conversely, $B \cap C \subseteq A \cap C$ since $B \subseteq A$. Thus the new edge $(v,w)$ has the same bag intersection as the old edge $(u,w)$, and its subtracted term in~\eqref{eq:poly-tree-score} is unchanged.

    Now let $D' = (T', \chi')$ denote the tree decomposition of $P$ after the process halts. Since the process has halted, there do not exist any distinct nodes $u$, $v$ of $T'$ such that $\chi'(u) \subseteq \chi'(v)$. Indeed, if such nodes existed, each variable in $\chi'(u)$ would occur in every bag on the path from $u$ to $v$. The bag of the first neighbor of $u$ on that path would therefore contain $\chi'(u)$, so another deletion would be possible. Furthermore, we claim that every clique of $G_P$ is contained in a bag of $T'$. To see this, fix a nonempty clique $K$ and root $T'$ arbitrarily. For each $x \in K$, let $T_x$ be the subtree of nodes whose bags contain $x$. Let $t_x$ be a node of minimum depth in $T_x$; then every node of $T_x$ is a descendent of $t_x$. Now let $x \in K$ be arbitrary with $t_x$ at maximal depth among the $t_y$ for $y \in K$. Then for each $y \in K\setminus\{x\}$, there is some atom of $P$ which contains both $x$ and $y$, since they are adjacent in $G_P$. Since $D'$ still covers every atom, there must exist a node $s$ which lies in both $T_x$ and $T_y$. Both $t_x$ and $t_y$ are on the root path to $s$, and $t_y$ must not be at greater depth than $t_x$. Hence $t_x$ lies on the path from $t_y$ to $s$, which lies in $T_y$, and so the bag at $t_x$ contains $y$. It also contains $x$, and thus $K \subseteq \chi'(t_x)$.

    Every surviving bag is the variable set of some atom of $P$, and so it is a clique. Hence each maximal clique equals the bag containing it. Conversely, by the preceding argument, there cannot be a surviving bag strictly contained in a larger clique. Thus the bags of $D'$ are precisely the maximal cliques of $G_P$, with each occurring once, and so $D'$ is a junction tree of $P$. Furthermore, we have that $(E_{D'}\circ\varphi)(h) = (E_D\circ\varphi)(h)$, and so if~\eqref{eq:poly-criterion} failed for the chosen $h$, then $h(\var(Q)) > \max_{\varphi \in \Hom(P,Q)} (E_{D'} \circ \varphi)(h)$. Then, as observed in~\cite[Section~4.2]{abokhamis2021bag}, a strict violation on this junction tree yields a database separating $Q$ from $P$. But $Q \contained P$, and so~\eqref{eq:poly-criterion} holds for every $h \in \entropic{\var(Q)}$.
\end{proof}

\begin{proof}[Proof of Lemma~\ref{lem:poly-tree}]
    Let $(Q,P)$ be an instance of $\ArAc$. Since $P$ is acyclic, we can compute a join tree $D=(T,\chi)$ for $P$ in linear time by known techniques~\cite{tarjan1984simple}. Root $T$ at an arbitrary node $r$. For each node $v$ of $T$, let $\alpha_v$ be its atom and $P_v$ be the query consisting of the atoms in the subtree rooted at $v$. Starting at the leaves, we compute for each $v$ the set $F_v$ of maps $f: \chi(v) \to \var(Q)$ that extend to a homomorphism from $P_v$ to $Q$. First, list the maps which send $\alpha_v$ to an atom of $Q$. Each atom of $Q$ which uses the same relation symbol gives at most one candidate, since its arguments determine the image of each variable in $\alpha_v$, and the repeated occurrences must fix the same image. We include a candidate $f$ in $F_v$ exactly when, for every child $u$ of $v$, there exists some $g \in F_u$ which agrees with $f$ on $S_u = \chi(u) \cap \chi(v)$. At a leaf, we keep every candidate\footnote{The test for agreement at each child is the bottom-up semijoin step of Yannakakis' algorithm~\cite{yannakakis1981algorithms}.}.

    We now show by induction that $f \in F_v$ if and only if $f$ extends to a homomorphism from $P_v$ to $Q$. At a leaf, $P_v$ contains only $\alpha_v$. At an internal node, any such homomorphism restricts, at each child $u$, to a map in $F_u$ which agrees with $f$ on $S_u$. Conversely, suppose $f \in F_v$. For each child, choose one such map and extend it inductively to a homomorphism on that child's subtree. Any variable which is shared by both $\alpha_v$ and a child subtree must occur at the child node itself, since the bags containing it are connected. Any variable shared by two child subtrees must also occur at $v$ and at both child nodes. Hence the chosen homomorphisms must agree with $f$ (and hence with each other) wherever their domains overlap. Furthermore, their union with $f$ is a homomorphism from $P_v$ to $Q$. In particular, if $F_r$ is empty, then $\Hom(P,Q)$ is empty. The canonical database of $Q$ has a homomorphism from $Q$ but none from $P$, which implies that $Q \not\contained P$. In this case, we return the one-node circuit on $\{ i \}$ with source $(-,\{ i \})$, which is invalid since its value is negative on a uniformly random bit.

    Now suppose that $F_r \neq \emptyset$. Since $P_r = P$, any map in $F_r$ must extend to a homomorphism from $P$ to $Q$, and hence Lemma~\ref{lem:poly-fixed-tree} applies. Let $I = \var(Q)$, and for $f \in F_v$ and $h \in \entropic{I}$, let $M_{v,f}(h)$ be the maximum, over all homomorphisms from $P_v$ to $Q$ which extend $f$, of the sum of the terms in~\eqref{eq:poly-tree-score} for $D$ indexed by $v$ and its descendants. If $v$ has parent $p$ in $T$, then its summand uses $S_v=\chi(v)\cap\chi(p)$, even though $p$ is outside of its subtree. At the root, we have that $S_r = \emptyset$. In either case, the summand at $v$ is determined by $f$. The preceding induction implies that we can combine any choices for the child subtrees, as long as their maps agree with $f$ on the respective intersections. Hence we can maximize the contribution of each child separately, which gives us
    \begin{equation}
        \label{eq:poly-tree-dp}
        M_{v,f}(h)
            = h(f[\chi(v)])-h(f[S_v])
              +\sum_{u\text{ child of }v}
                 \max_{\substack{g\in F_u\\g\text{ agrees with }f\text{ on }S_u}} M_{u,g}(h).
    \end{equation}
    By definition of $F_v$, each maximum is over a nonempty set.

    We now complete the reduction by constructing a circuit computing~\eqref{eq:poly-tree-dp}, from the leaves upward. For the term at $v$, we use a gate labeled $+$ with sources $(+,f[\chi(v)])$ and $(-,f[S_v])$. We compute each child maximum using binary $\max$ gates and add the child maxima to the term at $v$ using binary $+$ gates. For a maximum with only one input, we use that input directly. We construct the gate for each pair $(v,f)$ once, and reuse its value for every parent map that needs it, as in Figure~\ref{fig:entropy-circuit}. At the root, we take the maximum over $f \in F_r$, and we add its value to that of a source labeled $(-,I)$ at a final $+$ gate. We keep only the nodes with a path to this final gate. Thus the resulting circuit has a unique sink. Since $P_r = P$, its value is
    \[
        C(h) = \max_{\varphi \in \Hom(P,Q)}(E_D \circ \varphi)(h) - h(I).
    \]
    Then by Lemma~\ref{lem:poly-fixed-tree}, we have that $Q\contained P$ if and only if $C(h) \geq 0$ for every $h \in \entropic{I}$.

    Finally, if $Q$ has $s$ atoms, each set $F_v$ has at most $s$ maps. For each parent-child edge, we compare at most $s^2$ pairs of maps and use at most $s^2$ binary gates for the child maxima across all parent maps. The additions require at most one gate per parent map for each child, besides the gates for the local terms and the output. Agreement on an intersection can be checked directly given the maps, and each source label lists at most $\card{I}$ indices. Therefore, the circuit can be computed in polynomial time in the size of $(Q,P)$.
\end{proof}

\section{Missing proofs for Section~\ref*{sec:maximum-elimination}}
\label{app:maximum-elimination}

\begin{proof}[Proof of Lemma~\ref{lem:shared-key}]
    Each block $B$ is uniform and independent of the corresponding message $M$, and so the one-time-pad properties established before Definition~\ref{def:shared-key-encryption} entail that $C$ perfectly hides $M$, and that $M$ is recoverable from $(B,C)$. Within each list, the blocks use disjoint parts of the uniform key $K$, and so they are mutually independent.
\end{proof}

\begin{lemma}
    \label{lem:key-list-bound}
    The penalty in~\eqref{eq:poly-pad-penalty} satisfies the following properties.
    \begin{enumerate}
        \item For any list $\Lscr=((M_j,B_j,C_j))_{j=1}^n$ of triples of finite-valued random variables jointly distributed with a finite-valued random variable $K$, we have $\Delta(K,\Lscr) \geq 0$.
        \item For the same $K$ and $\Lscr$, we have $\sum_{j=1}^n H(M_j) \leq H(K) + \Delta(K,\Lscr)$.
        \item For every shared-key encryption scheme $(K,\vec{\Lscr})$, we have $\Delta(K,\Lscr_i) = 0$ for every $i$.
    \end{enumerate}
\end{lemma}
\begin{proof}[Proof of Lemma~\ref{lem:key-list-bound}]
    For parts~(1) and~(2), fix a joint distribution of $K$ and the entries of $\Lscr=((M_j,B_j,C_j))_{j=1}^n$, and set $\bfB = (B_1,\ldots,B_n)$. For part~(1), each $T_K(M_j,B_j,C_j)$ is nonnegative because it is the sum of a mutual information and two conditional entropies. Total correlation is also nonnegative, so~\eqref{eq:poly-pad-penalty} gives $\Delta(K,\Lscr) \geq 0$.

    For part~(2), we first bound $H(M_j)$ for each entry. Expanding $H(M_j,B_j\mid C_j)$ in both orders by the chain rule gives
    \[
        H(M_j \mid C_j) + H(B_j \mid M_j,C_j)
            \enspace=\enspace
        H(B_j \mid C_j) + H(M_j \mid B_j,C_j).
    \]
    Since $H(B_j\mid M_j,C_j) \geq 0$ and $H(B_j \mid C_j) \leq H(B_j)$ by conditioning, we have that $H(M_j \mid C_j) \leq H(B_j) + H(M_j\mid B_j,C_j)$. Adding $I(M_j;C_j) = H(M_j) - H(M_j\mid C_j)$ and summing over $j$ gives
    \[
        \sum_{j=1}^n H(M_j)
            \leq
        \sum_{j=1}^n \bigl(I(M_j;C_j)+H(M_j\mid B_j,C_j)\bigr) + \sum_{j=1}^n H(B_j).
    \]

    By the definition of total correlation, the last sum equals $\TC(B_1,\ldots,B_n) + H(\bfB)$. To bound $H(\bfB)$, the chain rule gives $H(\bfB) \leq H(K,\bfB) = H(K) + H(\bfB \mid K)$, where the inequality follows from the fact that $H(K \mid \bfB) \geq 0$. Applying the chain rule to the blocks and then using conditioning, we obtain
    \[
        H(\bfB \mid K)
            \enspace=\enspace
        \sum_{j=1}^n H(B_j\mid K,B_1,\ldots,B_{j-1})
            \enspace\leq\enspace
        \sum_{j=1}^n H(B_j\mid K).
    \]
    Substituting these bounds for $\sum_{j=1}^n H(B_j)$ gives
    \[
        \sum_{j=1}^n H(M_j)
            \enspace\leq\enspace
        H(K) + \sum_{j=1}^n T_K(M_j,B_j,C_j) + \TC(B_1,\ldots,B_n)
            \enspace=\enspace
        H(K) + \Delta(K,\Lscr).
    \]

    For part~(3), fix a shared-key encryption scheme $(K, \vec{\Lscr})$. Let $\Lscr_i=((M_j,B_j,C_j))_{j=1}^n$ be its $i^{th}$ list. By Lemma~\ref{lem:shared-key}, $C_j$ perfectly hides $M_j$, and so $I(M_j;C_j)=0$, and $M_j$ is recoverable from $(B_j,C_j)$, so $H(M_j \mid B_j,C_j) = 0$. By Definition~\ref{def:shared-key-encryption}, the encoding lengths in this list fix the positions of $B_j$ in $K$. Thus $B_j$ is a function of $K$, giving $H(B_j \mid K)=0$. These three equalities give $T_K(M_j,B_j,C_j)=0$ for every $j$. The blocks within $\Lscr_i$ are mutually independent by Lemma~\ref{lem:shared-key}, and so $\TC(B_1,\ldots,B_n)=0$ as well. Equation~\eqref{eq:poly-pad-penalty} then gives $\Delta(K,\Lscr_i) = 0$.
\end{proof}

\begin{proof}[Proof of Theorem~\ref{thm:poly-max-iip}]
    Let $\Phi$ be a $\UnaryMaxIIP$ instance on $I$, and let $F(\Phi)$ be the inequality in Definition~\ref{def:maximum-elimination-map}. Suppose first that $\Phi$ is valid. To prove that $F(\Phi)$ is valid, fix any jointly distributed family $X=(X_a)_{a \in J(I,\Shat)}$ of finite-valued random variables. Its restriction to $I$ has entropy function $h=h^I_X$. By the validity of $\Phi$, this $h$ satisfies~\eqref{eq:poly-pad-normalization}, and so there exists an $i$ such that $N(h) \leq E_i(h)$. For this $i$, the definition $M^i_j = X_{S^i_j}$ gives $E_i(h) = \sum_{j=1}^{n_i} h(S^i_j) = \sum_{j=1}^{n_i} H(M^i_j)$. Part~(2) of Lemma~\ref{lem:key-list-bound} bounds this sum for the chosen joint distribution, and part~(1) gives $\Delta(K,\Lscr_{i'}) \geq 0$ for each $i'\neq i$. Hence
    \[
        N(h)
            \enspace\leq\enspace
        \sum_{j=1}^{n_i} H(M^i_j)
            \enspace\leq\enspace
        H(K)+\Delta(K,\Lscr_i)
            \enspace\leq\enspace
        H(K) + \sum_{i'=1}^k \Delta(K,\Lscr_{i'}).
    \]
    By subtracting $N(h)$, we obtain~\eqref{eq:poly-pad-output}. Since $X$ was arbitrary, $F(\Phi)$ is valid.

    Conversely, suppose that $\Phi$ is invalid. We will choose a violating family on $I$ whose messages admit short encodings, and extend that family to violate $F(\Phi)$. Let $d = 1+ \max_{1 \leq i\leq k} n_i$. Since $\max_i L_i(h_0) < 0$ for some entropic $h_0$ on $I$,~\cite[Lemma~4.11]{abokhamis2021bag} entails that there exists a jointly distributed family $(X_s)_{s \in I}$ of finite-valued random variables with the following two properties. First, for every $S \subseteq I$, the tuple $X_S$ is uniform on $\supp(X_S)$, and second, the entropy function $h$ of this family satisfies $\max_i L_i(h) < -d$. Since $E_i(h) = N(h) + L_i(h)$ and $n_i < d$, we have for each $i$ that
    \[
        E_i(h) + n_i < N(h) - d + n_i < N(h).
    \]

    For each entry $S^i_j$ of $\Shat$, let $M^i_j = X_{S^i_j}$ and $\ell^i_j = \lceil H(M^i_j)\rceil$. By marginal uniformity, $H(M^i_j)= \log(\card{\supp(M^i_j)})$. Hence $2^{\ell^i_j} \geq \card{\supp(M^i_j)}$, and so there exists an injective encoding $e^i_j: \supp(M^i_j) \to \{ 0,1 \}^{\ell^i_j}$. The resulting message list $\Mscr_i = ((M^i_j,e^i_j))_{j=1}^{n_i}$ has encoded length
    \[
        \ell(\Mscr_i) = \sum_{j=1}^{n_i} \lceil H(M^i_j) \rceil
            \enspace\leq\enspace
        \sum_{j=1}^{n_i} H(M^i_j) + n_i
            \enspace=\enspace
        E_i(h) + n_i < N(h).
    \]
    Thus even the longest encoded list has length strictly less than $N(h)$.

    Let $L = \max_{1 \leq i \leq k} \ell(\Mscr_i)$ and draw a uniform $L$-bit key $K$ independently of $(X_s)_{s \in I}$. Use Definition~\ref{def:shared-key-encryption} with this key and these message lists to obtain the blocks $B^i_j$ and ciphertexts $C^i_j = e^i_j(M^i_j) \oplus B^i_j$. Define the family $X'$ on $J(I,\Shat)$ by taking $X'_s = X_s$ for $s \in I$, $X'_\kappa = K$, $X'_{b^i_j} = B^i_j$, and $X'_{c^i_j} = C^i_j$. These variables are jointly distributed because the blocks and ciphertexts are functions of $K$ and the original family. We have that $h^I_{X'} = h$, and so the shift term in~\eqref{eq:poly-pad-output} is still $N(h)$. Part~(3) of Lemma~\ref{lem:key-list-bound} gives $\Delta(K,\Lscr_i) = 0$ for every list of this scheme. The right-hand side of~\eqref{eq:poly-pad-output} on $X'$ therefore equals $H(K) - N(h) = L - N(h) < 0$. Hence $F(\Phi)$ is invalid.

    We now show how to compute $F(\Phi)$ from the coefficient lists of $\Phi$. Let $W = \sum_{i,S} \card{c_{i,S}}$ and $m = \sum_{i=1}^k n_i$. Both $W$ and $k$ are bounded by the input length, since the coefficients are unary and the input gives $k$ separate lists. For a subset $S$ which does not occur in any list, we have that $d_S = 0$. For each listed subset, we compute $d_S$ using zero for each omitted coefficient. Since $d_S \leq \sum_i \card{c_{i,S}}$, we have $\sum_S d_S \leq W$. The $i^{th}$ list of $\Shat$ contains $c_{i,S} + d_S$ copies of each listed nonempty $S$, and so $m \leq W + k \sum_S d_S \leq (k+1) W$. We can therefore write all the entries of $\Shat$ and all $\card{I}+1+2m$ indices of $J(I,\Shat)$ in polynomial time.

    To write~\eqref{eq:poly-pad-output} as a unary information inequality, expand each conditional entropy and mutual information in $T_K$ by its definition. Each entry contributes a constant number of signed entropy terms, and their index sets are explicit. For example, $H(M^i_j\mid B^i_j,C^i_j)$ contributes a positive term on $S^i_j \cup \{ b^i_j,c^i_j \}$ and a negative term on $\{ b^i_j,c^i_j \}$. The total correlation for list $i$ contributes $n_i$ positive terms and one negative term, and the shift contributes at most $\sum_S d_S \leq W$ terms when written with unit coefficients. Including $H(K)$, there are $O(1 + m + k + W)$ signed terms, each on an explicitly listed subset of $J(I,\Shat)$. For each subset $A$ occurring in this expansion, let $p_A$ and $n_A$ denote the number of its positive and negative occurrences, respectively. For any entropic $h'$ on $J(I,\Shat)$, the terms on $A$ therefore sum to $(p_A-n_A)h'(A)$. For example, the term $H(K)$ in~\eqref{eq:poly-pad-output} gives one positive occurrence of $\{ \kappa \}$, and each of the $m$ entries gives a negative occurrence when we expand $H(B^i_j\mid K) = H(B^i_j,K)-H(K)$. Hence the coefficient on $\{ \kappa \}$ is $1-m$. We include a pair $(A, p_A - n_A)$ in $F(\Phi)$ if and only if $p_A \neq n_A$. We increment $p_A$ for each term $+h'(A)$ in the expansion, and we increment $n_A$ for each term $-h'(A)$. The inequality $\sum_A \card{p_A - n_A} \leq \sum_A(p_A + n_A)$ bounds the unary coefficient lengths by the number of signed terms. Therefore we can construct the unary representation of $F(\Phi)$ in polynomial time. By Corollary~\ref{cor:poly-small-mass}, the unary reduction, and the inclusion $\UnaryIIP \leq_p \IIP$, we obtain $\MaxIIP\leq_p\IIP$.
\end{proof}

\end{document}